\def\PrismTwoColumn{}
\documentclass[journal=jctcce,manuscript=article,layout=twocolumn]{achemso}
\setkeys{acs}{articletitle=true}
\SectionNumbersOn

\usepackage{amsmath,amssymb}
\usepackage{dsfont}
\usepackage[T1]{fontenc}
\usepackage{txfonts}
\ifdefined\PrismTwoColumn
  \makeatletter\input{size10.clo}\makeatother\normalsize
\fi
\usepackage{microtype}
\usepackage{booktabs,tabularx,array,listings}
\usepackage{xcolor}
\usepackage[colorlinks,citecolor=blue,linkcolor=black,urlcolor=black]{hyperref}
\usepackage{orcidlink}
\hypersetup{pdftitle={PRISM},pdfauthor={Jan Dvorak, William Earwood,
Carlos Marante, Siddhartha Chattopadhyay, Thomas C. Allison, Luca Argenti}}

\newcommand{\software}[1]{\textup{\textsc{#1}}}
\lstdefinestyle{prismcode}{
    basicstyle=\ttfamily, columns=fullflexible, keepspaces=true,
    showstringspaces=false, breaklines=true, breakatwhitespace=false,
    breakautoindent=false, breakindent=0pt,
    keywordstyle=\normalfont\ttfamily, commentstyle=\normalfont\ttfamily,
    stringstyle=\normalfont\ttfamily, language={}, alsoother={_}
}
\DeclareRobustCommand{\code}[1]{\lstinline[style=prismcode]{#1}}
\newcolumntype{P}[1]{>{\raggedright\arraybackslash}p{#1}}
\newcolumntype{Y}{>{\raggedright\arraybackslash}X}

\makeatletter
\newcommand{\maxwidth}{\ifdim\Gin@nat@width>\linewidth\linewidth\else\Gin@nat@width\fi}
\makeatother
\setkeys{Gin}{width=\maxwidth,keepaspectratio}
\title{\software{Prism}: Polycentric Routines
 for Ionization and Scattering in Molecules}

\author{Jan Dvo\v{r}\'{a}k\,\orcidlink{0000-0002-3013-8831}}
\email{jan.dvorak@ucf.edu}
\affiliation{Department of Physics, University of Central Florida,
Orlando, Florida 32816, USA}
\author{William Earwood\,\orcidlink{0000-0002-2242-1573}}
\affiliation{Theory, Modelling, and Simulation Group, Material Data Division,
National Institute of Standards and Technology, 100 Bureau Drive, Gaithersburg, Maryland 20899, USA}
\author{Carlos Marante\,\orcidlink{0000-0002-8254-7805}}
\affiliation{Department of Physics, University of Central Florida,
Orlando, Florida 32816, USA}
\author{Siddhartha Chattopadhyay\,\orcidlink{0000-0002-2436-3477}}
\affiliation{Theory, Modelling, and Simulation Group, Material Data Division,
National Institute of Standards and Technology, 100 Bureau Drive, Gaithersburg, Maryland 20899, USA}
\alsoaffiliation{Institute for Soft Matter Synthesis and Metrology,
Georgetown University, Washington, DC 20057, USA}
\author{Thomas C. Allison\,\orcidlink{0000-0003-4848-4043}}
\affiliation{Theory, Modelling, and Simulation Group, Material Data Division,
National Institute of Standards and Technology, 100 Bureau Drive, Gaithersburg, Maryland 20899, USA}
\author{Luca Argenti\,\orcidlink{0000-0003-1093-4379}}
\email{luca.argenti@ucf.edu}
\affiliation{Department of Physics, University of Central Florida,
Orlando, Florida 32816, USA}
\alsoaffiliation{CREOL, University of Central Florida,
Orlando, Florida 32816, USA}


\begin{document}
\renewcommand{\thefootnote}{\textit{\alph{footnote}}}

\begin{abstract}
We present the first public release of \software{Prism}\footnote{Certain software is identified in this paper to foster understanding. Such identification does not imply recommendation or endorsement by the National Institute of Standards and Technology, nor does it imply that the materials or equipment identified are necessarily the best available for the purpose.}, a standalone
library for evaluating one- and two-electron integrals in a hybrid
Gaussian--B-spline basis for molecular photoionization and electron
scattering. Multicenter quadrature resolves the integrands, while
evaluation in terms of retained molecular orbitals limits the cost of
large Gaussian bases. The library supports both length and velocity
gauges. We assess accuracy through cross sections calculated with
\software{Astra} for pyrazine, displaced noble-gas atoms, the hydrogen
molecular ion, and molecular hydrogen,
comparing with independent calculations and experiment.
The runtime drops with the order of the point group, by a factor of 40
in $D_{2h}$, the largest group supported. For pyrazine in this symmetry,
with identical basis sets and target states, \software{Prism} is 360
times faster than \software{GBTOlib}~4 and requires 36 times less memory.
Mg-porphyrin illustrates access to
larger molecules, although extending the physical model remains
computationally demanding. These capabilities support accurate continuum
models and future studies of strong-field processes and coupled
electronic and nuclear motion.

\end{abstract}

\section{\label{sec:introduction}Introduction}

Molecular photoionization and electron scattering probe molecular structure
and dynamics, informing atmospheric and astrophysical modeling, plasma
processing, and radiation biology
\cite{Reid2003PAD,Campbell2016Atmospheres,Hrodmarsson2023Photoprocesses,Bartschat2016Collisions,Gorfinkiel2017Biological}.
Attosecond experiments extend these studies to the natural time scale of
electronic motion
\cite{Corkum2007Attosecond,Nisoli2017Molecules,Pazourek2015Chronoscopy,Loriot2024ChargeDistribution,Driver2024XrayDelays,Ji2025CoreChronoscopy}
and reveal
its coupling to nuclear motion \cite{Cattaneo2018Dynamics}.
Predicting the outcomes of these processes and interpreting experiments
require an accurate description of the molecular states, the unbound
electron, and their interactions with one another and with applied fields
\cite{Martin2026Tutorial,Koll2026Entanglement,Tennyson2024Primer}.

The electronic continuum presents different requirements from those of molecular
bound states. Near the nuclei, the electron wave function varies rapidly
under the Coulomb attraction, while farther away it remains oscillatory
and extends beyond the molecule. Gaussian-type orbitals provide an
efficient description of bound states and are widely used in quantum
chemistry because their one- and two-electron integrals can be evaluated
analytically \cite{McMurchie1978Integrals,Obara1986Integrals}.
Representing an extended oscillatory continuum with
Gaussians, however, requires carefully chosen functions over a wide range
of spatial scales. Enlarging this basis can introduce near-linear
dependence, particularly among diffuse functions, making accurate
calculations increasingly difficult for larger molecules and continuum
spaces \cite{Marante2017XCHEM,Masin2020UKRmol}.
Numerical functions offer direct control over radial
resolution and spatial extent. A hybrid basis of Gaussians and numerical
functions therefore
retains access to established quantum-chemistry descriptions of the target
while providing a numerical representation of the continuum electron.

Such hybrid bases are already used in molecular ionization and scattering.
Gaussians have been combined with a discrete-variable
representation~\cite{Rescigno2005HybridDVR,Yip2008HybridDVR,Yip2014HybridDVR}
and with B-splines~\cite{Marante2014GABS,Marante2017Interface}.
\software{GBTOlib}, the integral library of the \software{UKRmol+} suite,
evaluates integrals with atom-centered Gaussians and a continuum basis of
Gaussians, B-splines, or both \cite{Masin2020UKRmol,Houfek2024UKRmolScripts,Masin2026GBTOlib}.
\software{Xchem} combines localized Gaussian orbitals with auxiliary
single-center Gaussians and an outer B-spline basis
\cite{Marante2017Interface,Marante2017XCHEM,Borras2024XCHEM}.
This avoids integrals involving overlap between
B-splines and off-center Gaussians, but retains the limitations of a Gaussian
continuum basis within the molecule. Extending the B-splines into this
region requires these mixed integrals, whose evaluation can be
computationally expensive
\cite{Masin2020UKRmol}.

Here we introduce \software{Prism}, Polycentric Routines for Ionization
and Scattering in Molecules, a standalone integral library designed to
reduce this cost. It evaluates one- and two-electron integrals in a hybrid
Gaussian--B-spline basis, including the transition integrals needed for
both length- and velocity-gauge calculations.
The two-electron evaluation is organized primarily in terms of Gaussian
molecular orbitals and primitive B-splines, using multicenter quadrature
based on the modified Becke partition developed for continuum integrands
\cite{Gharibnejad2021Quadrature}. Atom-centered grids resolve localized
structure near the nuclei, and an extended central grid covers the
remaining domain. A final transformation expresses the integrals in the
hybrid orbital basis for the subsequent many-electron calculation.

Local resolution through multiple centers is also established in other
continuum methods. \software{Tiresia} uses multicenter B-splines within
density-functional theory \cite{Toffoli2024Tiresia}, and the overset-grid
complex Kohn method represents the continuum wave function on an extended
central grid and atom-centered subgrids
\cite{Greenman2017Overset,Marante2020CoreIonization,Liu2025Overset}.
In \software{Prism}, the atomic grids serve integral evaluation, while the
B-spline continuum basis remains centered at a common origin. Gaussian
orbitals provide additional local continuum flexibility near the nuclei.
This distinction matters when enlarging the calculation: accurate
integration and an adequate orbital representation impose separate
requirements.

In a pyrazine calculation with identical basis sets and target states,
\software{Prism} required 74 seconds and 19 GiB\footnote{One gibibyte (GiB) equals $2^{30}$ bytes.} of peak
memory, compared with 7 hours 24 minutes and 692 GiB for
\software{GBTOlib}~4, on 64 threads of the same workstation. The elapsed-time
ratio was about 360 for the configurations used in this comparison.
Enlarging the atomic Gaussian basis from triple- to quadruple-zeta quality
at fixed retained molecular-orbital space increased the \software{Prism}
runtime by only about 40\%. We also explore larger continuum angular
spaces and demonstrate integral generation for the 37-atom Mg-porphyrin
molecule. Thread parallelism and controls that trade runtime for memory
extend the range of calculations accessible on a single shared-memory node.

These capabilities support the development of high-accuracy continuum
models for small and medium-sized molecules and the extension of
multichannel calculations to larger targets. They are also relevant to
strong-field ionization, where repeated photon absorption populates higher
partial waves and electron motion can require an extended radial domain
\cite{Brown2020RMT}. For studies involving nuclear motion, the electronic
calculation must be repeated at many geometries
\cite{Martin2026Tutorial}, so reducing the integral
cost at each geometry can substantially reduce the total preparation time.

\software{Prism}, which runs independently, is intended for subsequent
photoionization and scattering calculations with many-electron molecular
close-coupling programs such as \software{Astra}
\cite{Randazzo2023ASTRA,Marante2026SurfaceMatching,Chattopadhyay2026ElectronScattering}.
While \software{Prism} output is designed for \software{Astra}, which
has not been released, other molecular photoionization and
electron-scattering suites can employ \software{Prism} through
external programs that convert the integral output to their required
formats.
In this work, we use
\software{Astra} observables to assess numerical accuracy.
The tests distinguish errors in the integrals from limitations of the
continuum basis and the many-electron model. Their purpose is to validate
\software{Prism} and establish practical guidance for its use, rather than
to converge every aspect of the physical description of each example.
Comparisons across molecular sizes, atomic displacements, and retained
orbital spaces identify how geometry and basis choices affect grid
requirements and computational cost. These trends guide the choice of
settings for other molecules, with convergence checked for the application
of interest.

After introducing the integral formulation in
Sec.~\ref{sec:methods}, we assess numerical accuracy
in Sec.~\ref{sec:physics-tests} through pyrazine photoionization, displaced
noble-gas atoms, gauge comparisons in H$_2^+$ and H$_2$, and electron scattering from H$_2$.
Mg-porphyrin illustrates the opportunities and computational demands of
extending these calculations to larger molecules. We then quantify runtime
and memory requirements in Sec.~\ref{sec:technical-capabilities} and discuss
practical grid selection in Sec.~\ref{sec:grid-selection}, before concluding
in Sec.~\ref{sec:conclusions}.
Appendix~\ref{sec:codebase} describes the software, its input and
output files, and how to run it.

\section{\label{sec:methods}Hybrid-basis integral formulation}
In this section, we define the Gaussian--B-spline basis and the one- and
two-electron integrals, then describe their evaluation and transformation
to the final hybrid basis. Hartree atomic units~\cite{Mohr2025CODATA}
are used throughout this work unless stated otherwise.

\subsection{\label{sec:method-basis}Basis functions and orthogonalization}

We expand the real Gaussian molecular orbitals $g_a$ in contracted atomic
functions centered at fixed nuclear positions $\mathbf R_A$ as
\begin{equation}
 g_a(\mathbf r)=\sum_A\sum_\mu c_{A\mu,a}\,\gamma_{A\mu}(\mathbf r),
 \label{eq:gaussian-mos}
\end{equation}
where $A$ labels nuclei, $\mu$ labels contracted atomic basis functions on
each nucleus, and $c_{A\mu,a}$ are expansion coefficients. We write these
atomic functions as
\begin{equation}
 \gamma_{A\mu}(\mathbf r)=r_A^{\ell_{A\mu}}
 X_{\ell_{A\mu}m_{A\mu}}(\hat{\mathbf r}_A)
 \sum_j d_{A\mu j}e^{-\alpha_{A\mu j}r_A^2}.
 \label{eq:contracted-gaussian}
\end{equation}
Here $\mathbf r_A=\mathbf r-\mathbf R_A$, $r_A=|\mathbf r_A|$, and
$\hat{\mathbf r}_A=\mathbf r_A/r_A$. The indices $\ell_{A\mu},m_{A\mu}$
specify the normalized real spherical harmonic, while $j$ labels the
Gaussian primitives with exponents $\alpha_{A\mu j}>0$ and contraction
coefficients $d_{A\mu j}$ that include normalization factors.
The set $\{g_a\}$ contains target orbitals and optional Gaussian virtual
orbitals. The latter supplement the continuum orbital space without
enlarging the target Gaussian space.
The numerical functions are centered at the origin of the coordinate system,
\begin{equation}
 b_{n\ell m}(\mathbf r)=N_n\frac{B_n(r)}{r}X_{\ell m}(\hat{\mathbf r}),
 \qquad N_n^{-2}=\int_0^{R_B}B_n(r)^2\,\mathrm dr.
 \label{eq:spline-basis}
\end{equation}
where $r=|\mathbf r|$, $\hat{\mathbf r}=\mathbf r/r$, and $B_n$ is an
order-$k$ B-spline (degree $k-1$) supported on at most $k$ consecutive knot
intervals within radius $R_B$ (ref~\citenum{Bachau2001BSplines}). In each angular channel $\ell=0,\ldots,\ell_B$, we omit the
first $\min(\ell+1,k)$ B-splines to enforce regularity at the origin.
We also omit the last $k-1$ B-splines, which are built on the repeated
knot at $R_B$. The retained functions are supported entirely within $R_B$
and coincide with B-splines of the knot sequence continued beyond $R_B$,
where \software{Astra} supplies the remaining radial functions with the
same order and node spacing.
The radius $R_B$ must be large enough that the Gaussian orbitals are
negligible near and beyond it, a condition that \software{Prism} checks
(Appendix~\ref{sec:inputs}). The numerical radial functions beyond the
molecular region then have negligible overlap and exchange with the
Gaussian orbitals, so
that the integrals defined in Sec.~\ref{sec:integral-definitions} for the
B-splines within $R_B$ are all that the hybrid basis requires.
We construct the real harmonics from associated Legendre functions without
the Condon--Shortley phase, using cosine components for $m>0$ and sine
components for $m<0$.

\begin{figure}[tbp]
    \centering
    \includegraphics{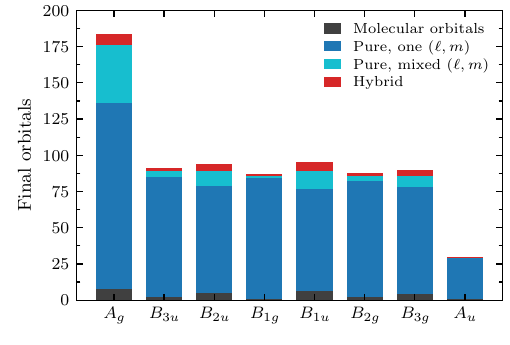}
    \caption{\label{fig:orbital-census}
    Composition of the final hybrid basis for pyrazine in each
    irreducible representation, from the cc-pVTZ calculation of
    Sec.~\ref{sec:pyrazine} (order-seven B-splines on 34 nodes up to
    15~bohr [$1\,\mathrm{bohr}=1\,a_0=5.29177210544\times10^{-11}\,\mathrm{m}$], $\ell_B=4$, 29 molecular orbitals).}
\end{figure}

In the molecular region, the B-splines overlap with the polycentric
Gaussian orbitals. The close-coupling matrix elements are most
conveniently assembled in an orthonormal orbital basis that contains the
Gaussian molecular orbitals unchanged and complements them with functions
built from the B-splines. To be orthogonal to the molecular orbitals,
some of these functions must hybridize with them. A brute-force
orthogonalization that mixes every B-spline with every Gaussian orbital
turns all the complementary functions into hybrids with neither a
definite radial localization nor definite angular quantum numbers, which
makes the subsequent integral transformations considerably more
expensive. The procedure described below instead preserves a pure
B-spline form and a definite angular factor $X_{\ell m}$ for as many
functions as possible.

We orthogonalize the basis within each point-group irreducible representation.
We first orthonormalize the target Gaussian block and append the selected
virtual orbitals with their input coefficients unchanged. Their orthogonality
to the target orbitals and to each other is checked in the final basis.
The Gaussian orbitals therefore form an orthonormal set,
$\langle g_a|g_b\rangle=\delta_{ab}$, and the projector onto the space
they span is
\begin{equation}
 \hat P_G=\sum_a|g_a\rangle\langle g_a|.
 \label{eq:gaussian-projector}
\end{equation}
For each B-spline channel with fixed $(\ell,m)$, we diagonalize this
projector within the space spanned by the B-splines of the channel.
In terms of the overlaps
\begin{equation}
 S^{BG}_{na}=\langle b_{n\ell m}|g_a\rangle,\qquad
 S^{B}_{n n^{'}}=\langle b_{n\ell m}|b_{n^{'}\ell m}\rangle,
 \label{eq:channel-overlap}
\end{equation}
the matrix of the projector between B-splines is
$P^G_{nn^{'}}=\langle b_{n\ell m}|\hat P_G|b_{n^{'}\ell m}\rangle
=(S^{BG}S^{BG\,\mathsf T})_{nn^{'}}$, and its
eigenfunctions $\phi=\sum_nv_nb_{n\ell m}$, with coefficient vector
$\mathbf v$, satisfy the generalized
eigenproblem
\begin{equation}
 P^G\mathbf v=\lambda S^B\mathbf v,\qquad
 \mathbf v^{\mathsf T}S^B\mathbf v=1.
 \label{eq:channel-projector}
\end{equation}
The eigenvalue $\lambda=\langle\phi|\hat P_G|\phi\rangle$, with
$0\leq\lambda\leq1$, is the squared norm of the projection of the
normalized eigenfunction $\phi$ onto the Gaussian space, and $1-\lambda$
is the squared norm of its component orthogonal to that space. We solve
Eq.~\eqref{eq:channel-projector} through a
singular-value decomposition after Cholesky factorization of $S^B$,
avoiding explicit formation of $P^G$.
By construction, the rank of $\hat P_G$ equals the number $N_G$ of
Gaussian orbitals in the irreducible representation, which is typically
one to two orders of magnitude smaller than the number of radial
B-spline functions with a given $\ell$ and $m$. In each channel,
therefore, at
most $N_G$ eigenvalues differ from zero. All the other eigenfunctions,
identified by a value of $\lambda$ below a projection threshold, are
orthogonal to every Gaussian orbital. They enter the final basis as
pure B-spline functions, with no Gaussian component and a well-defined
angular factor $X_{\ell m}$.
We then combine the remaining eigenfunctions, at most $N_G$ per channel,
across the angular channels of the irreducible representation and repeat
the diagonalization. Since the rank of the projector is still bounded by
$N_G$, most of these combinations have vanishing projection as well and
are additional pure B-spline functions. Of the few combinations that are
left, which once again are at most $N_G$, we discard those whose component
orthogonal to the Gaussian space has squared norm $1-\lambda$ below a
second threshold, since they are numerically contained in the Gaussian
space. Only the others hybridize with the
Gaussian orbitals. Modified Gram--Schmidt orthogonalizes them against the
preceding functions. Within each null space of the projector, where the
eigenfunctions are degenerate, we diagonalize the radial coordinate $r$,
which localizes the pure B-spline functions radially and defines them
uniquely, with the choice that the largest B-spline coefficient is
positive.

We express the resulting B-spline-derived orbitals as
\begin{equation}
 h_i=\sum_p T_{pi}b_p+\sum_a U_{ai}g_a,
 \label{eq:hybrid-basis}
\end{equation}
where $p=(n,\ell,m)$ and $T,U$ are B-spline and Gaussian coefficient blocks.
Together, the Gaussian orbitals $g_a$ and B-spline-derived orbitals $h_i$
form the final hybrid basis for subsequent photoionization and
electron-scattering calculations. This basis satisfies
$C^{\mathsf T}SC=\mathds{1}$ to the requested tolerance, where $C$ contains
its expansion coefficients in $\{\gamma_{A\mu},b_p\}$ and $S$ is the
corresponding overlap matrix.

\begin{figure}[tbp]
    \centering
    \includegraphics{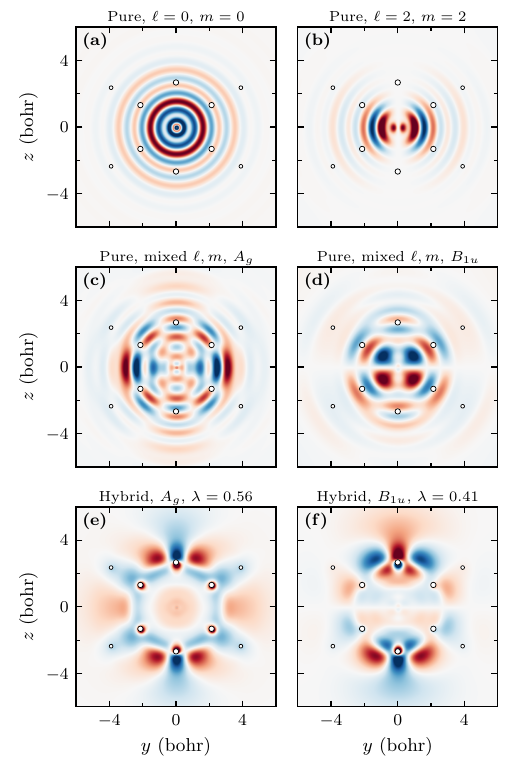}
    \caption{\label{fig:hybrid-orbitals}
    Orbitals of the final hybrid basis for pyrazine in the molecular
    plane, for the calculation of Fig.~\ref{fig:orbital-census}.
    Circles mark the nuclei, and red and blue
    denote opposite signs, on a scale chosen separately in each panel.
    (a), (b) Pure B-spline functions of $A_g$ symmetry with a definite
    angular factor $X_{\ell m}$.
    (c), (d) Pure B-spline functions that combine several angular
    channels.
    (e), (f) Hybrid functions. The B-spline part of each is an
    eigenfunction of the Gaussian projector within the B-spline space,
    with the eigenvalue $\lambda$ indicated. All six functions are
    orthogonal to the molecular orbitals.}
\end{figure}

Figures~\ref{fig:orbital-census} and~\ref{fig:hybrid-orbitals}
illustrate the outcome of this procedure for the pyrazine calculation of
Sec.~\ref{sec:pyrazine}, which has 29 molecular orbitals and 730
B-spline functions. Of the latter, 621 are pure B-spline functions of a
single angular channel, 80 are pure B-spline functions that combine
several channels, and only 29, as many as the molecular orbitals,
hybridize. None is discarded. The pure functions are orthogonal to every
molecular orbital even though they occupy the same region as the atoms,
as Figs.~\ref{fig:hybrid-orbitals}(a)--(d) show.

\subsection{\label{sec:integral-definitions}One- and two-electron integrals}

In what follows, $f_a$, $f_b$, $f_c$, and $f_d$ denote generic real
orbitals, which may belong to the final hybrid basis or to the
intermediate bases introduced below. \software{Prism}
supplies the one- and two-electron integrals of the final hybrid orbitals
for constructing the
Hamiltonian and transition matrices for photoionization or electron-scattering calculations. We define the one-electron integrals
$O_{ab}=\langle f_a|\hat O|f_b\rangle$ for overlap, kinetic energy, and
nuclear attraction using, respectively,
\begin{equation}
 \hat O\in\left\{\mathds{1},\;-\frac12\nabla^2,\;
 -\sum_A\frac{Z_A}{|\mathbf r-\mathbf R_A|}\right\},
 \label{eq:one-body-operators}
\end{equation}
where $Z_A$ is the positive charge number of nucleus $A$.
Electric multipole $Q_{ab}^{LM}$ and Cartesian gradient $D_{ab}^q$ matrices are
\begin{equation}
 \begin{array}{rl}
 \displaystyle Q^{LM}_{ab}&\displaystyle=
 \sqrt{\frac{4\pi}{2L+1}}\,
 \langle f_a|r^LX_{LM}(\hat{\mathbf r})|f_b\rangle,\\[6pt]
 \displaystyle D^{q}_{ab}&\displaystyle=
 \langle f_a|\partial_q|f_b\rangle,\qquad q=x,y,z
 \end{array}
 \label{eq:transition-operators}
\end{equation}
with $-L\leq M\leq L$. For $L=1$, components
$M=1,-1,0$ of the multipole give the length-gauge $x,y,z$ matrices. The ket derivative $D^q$
provides the velocity-gauge momentum matrix $-\mathrm iD^q$ and is
antisymmetric when boundary terms vanish. The other matrices are symmetric.
The multipoles with $L>1$ serve the long-range part of the calculation.
Beyond the molecular region, the interchannel coupling is represented
exactly by a multipole expansion, whose coefficients are the transition
multipole moments of the ion, obtained by contracting these matrices with
the one-body transition density matrices~\cite{Randazzo2023ASTRA}.

Using the pair density $\rho_{ab}(\mathbf r)=f_a(\mathbf r)f_b(\mathbf r)$,
the two-electron Coulomb integrals are
\begin{equation}
 (ab|cd)=\int\!\!\int\frac{\rho_{ab}(\mathbf r)\rho_{cd}(\mathbf r^{'})}
 {|\mathbf r-\mathbf r^{'}|}\,\mathrm d^3r\,\mathrm d^3r^{'}.
 \label{eq:coulomb-integral}
\end{equation}
Each parenthesis groups functions at one electron coordinate.
\software{Prism} supplies two-electron integrals with at least two of the
four indices in the target Gaussian space. These suffice for ionization
and scattering with a single continuum electron, where each many-electron
basis state has at most one electron outside the target space. The other
indices may span the full hybrid basis, including the Gaussian virtual
orbitals and the B-spline-derived orbitals.

We evaluate these integrals in intermediate bases and then transform them
to the final hybrid basis. One-electron integrals use the mixed atomic
basis $\{\gamma_{A\mu},b_p\}$, while two-electron integrals use Gaussian
molecular orbitals ($G$) and primitive B-spline functions ($B$) in four classes:
\begin{equation}
 (GG|GG),\quad(BG|GG),\quad(BB|GG),\quad(BG|BG).
 \label{eq:integral-classes}
\end{equation}
Here $G$ includes both target and selected virtual Gaussian orbitals.
Section~\ref{sec:one-electron-method} describes one-electron evaluation,
Secs.~\ref{sec:multicenter-quadrature} and~\ref{sec:two-electron-method}
describe the quadrature and two-electron evaluation, and
Sec.~\ref{sec:hybrid-transform} gives the final two-electron transformation.

\subsection{\label{sec:one-electron-method}One-electron evaluation}

We evaluate the one-electron matrices in
Eqs.~(\ref{eq:one-body-operators}) and~(\ref{eq:transition-operators})
in the mixed atomic basis (AO), treating the Gaussian--Gaussian,
B-spline--B-spline, and mixed blocks separately, then transform them as
$O^{\mathrm{final}}=C^{\mathsf T}O^{\mathrm{AO}}C$.
Gaussian--Gaussian blocks are evaluated analytically using the
McMurchie--Davidson method~\cite{McMurchie1978Integrals,Helgaker2000Book}.
The one-electron integrals are a minor part of the computational cost,
which is dominated by the two-electron classes of
Sec.~\ref{sec:two-electron-method}.

For B-spline--B-spline blocks, we evaluate the angular integrals
analytically and the radial integrals by Gauss--Legendre quadrature on
knot intervals. The overlap and kinetic energy are diagonal in $(\ell,m)$,
while multipoles and off-center nuclear attraction involve Gaunt
coefficients~\cite{Varshalovich1988AngularMomentum}. For nuclear
attraction, the Laplace expansion requires ranks only up to
$L=\ell+\ell^{'}$ between channels $\ell,\ell^{'}$, and we split the
radial integration at $|\mathbf R_A|$.
Gradient matrices use analytic derivative couplings between channels
with $\ell^{'}=\ell\pm1$.

For Gaussian--B-spline blocks, we define the central harmonic projection of each
Gaussian atomic function and its overlap with a B-spline function as
\begin{equation}
 \begin{array}{rl}
 \displaystyle \gamma^{A\mu}_{\ell m}(r)&\displaystyle=
 \int X_{\ell m}(\hat{\mathbf r})\gamma_{A\mu}(\mathbf r)
 \,\mathrm d\Omega,\\[6pt]
 \displaystyle \langle b_{n\ell m}|\gamma_{A\mu}\rangle&\displaystyle=
 N_n\int_0^{R_B}rB_n(r)\gamma^{A\mu}_{\ell m}(r)\,\mathrm dr.
 \end{array}
 \label{eq:mixed-overlap}
\end{equation}
We evaluate the angular projection in Eq.~(\ref{eq:mixed-overlap})
analytically. The key relation is the expansion of an off-center Gaussian
about the origin~\cite{Kaufmann1989SingleCentre},
\begin{equation}
 \begin{array}{rl}
 \displaystyle e^{-\alpha|\mathbf r-\mathbf R_A|^2}=&\displaystyle
 4\pi\,e^{-\alpha(r^2+|\mathbf R_A|^2)}\\[5pt]
 &\displaystyle{}\times\sum_{\ell m}i_\ell(2\alpha r|\mathbf R_A|)\,
 X_{\ell m}(\hat{\mathbf r})\,X_{\ell m}(\hat{\mathbf R}_A),
 \end{array}
 \label{eq:gaussian-single-center}
\end{equation}
where $i_\ell$ is the modified spherical Bessel function of the first
kind~\cite[Eq.~10.47.7]{DLMF} and $\hat{\mathbf R}_A=\mathbf R_A/|\mathbf R_A|$. Each harmonic
component of a Gaussian primitive is therefore an explicit function of
$r$. For shells with $\ell_{A\mu}>0$, the factor
$r_A^{\ell_{A\mu}}X_{\ell_{A\mu}m_{A\mu}}(\hat{\mathbf r}_A)$ is
translated to the origin with the addition theorem for solid harmonics,
and the resulting products of harmonics are reduced with Gaunt
coefficients. Only the radial quadrature in
Eq.~(\ref{eq:mixed-overlap}) is left.
Kinetic and gradient elements use B-spline derivatives, while multipoles
introduce additional Gaunt couplings. For nuclear attraction, we include
the Coulomb factor in the Gaussian projection through the integral
transform~\cite{Helgaker2000Book}
\begin{equation}
 \frac1d=\frac{2}{\sqrt\pi}\int_0^\infty
              e^{-t^2d^2}\,\mathrm dt,\qquad d>0,
 \label{eq:laplace-gaussian}
\end{equation}
with $d=|\mathbf r-\mathbf R_A|$.
The transform replaces the Coulomb factor with Gaussians centered on the
attracting nucleus. Since the product of two Gaussians is a Gaussian at
an intermediate center, the expansion in
Eq.~(\ref{eq:gaussian-single-center}) applies for each value of $t$, and
only the auxiliary integral over $t$ is left for quadrature.
For primitive exponent $\alpha$,
$t=\sqrt\alpha\,u/\sqrt{1-u^2}$ maps the auxiliary integral onto
$0<u<1$ for Gauss--Legendre quadrature.

\subsection{\label{sec:multicenter-quadrature}Multicenter partition and quadrature}

\begin{figure}[tbp]
    \centering
    \includegraphics{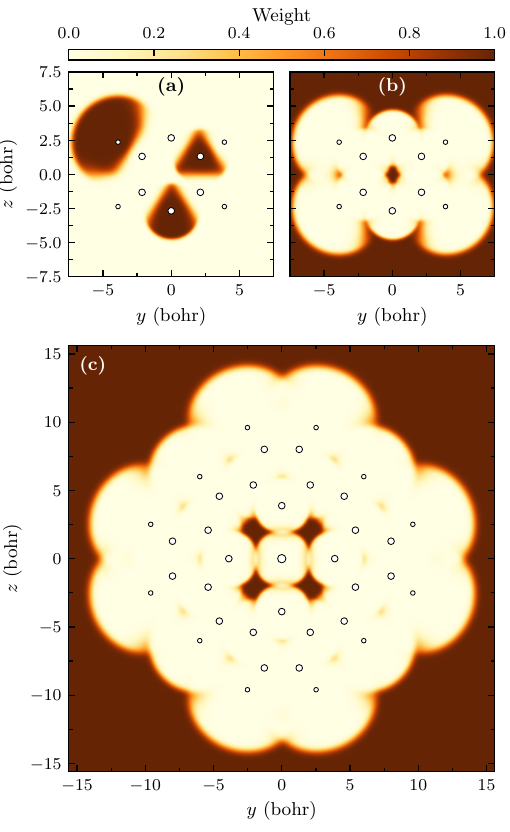}
    \caption{\label{fig:partition-weights}
    Partition weights in the molecular plane, from
    Eqs.~(\ref{eq:partition-weights})--(\ref{eq:atomic-damping}). Circles
    mark the nuclei. (a) Sum of the weights $w_A$ of three atoms of
    pyrazine, one of each element, with grid radii of 3~bohr for C and N
    and 5~bohr for H. (b) Weight $w_0$ of the central grid for pyrazine.
    (c) Weight $w_0$ of the central grid for Mg-porphyrin, with the grid
    radii of Table~\ref{tab:porphyrin-grids}, on the same length scale.}
\end{figure}

By default, \software{Prism} evaluates all four two-electron integral classes in
Eq.~(\ref{eq:integral-classes}), including $(GG|GG)$, numerically.
The multicenter quadrature uses a central spherical grid and atom-centered
spherical grids, which may overlap. Disjoint $BG$ densities are treated
separately through multipole moments (Sec.~\ref{sec:two-electron-method}).
Analytic $(GG|GG)$ integrals can also be imported from \software{Dalton}
(Appendix~\ref{sec:codebase}). We label the atomic grids by the nuclear
index $A>0$ and the central grid by $A=0$, with $\mathbf R_0=\mathbf 0$.
The modified Becke
partition~\cite{Gharibnejad2021Quadrature} assigns atomic weights $w_A$
for $A>0$ and the central weight $w_0$,
\begin{equation}
 w_A(\mathbf r)=\beta_A(\mathbf r)c_A(d_A),\qquad
 w_0(\mathbf r)=1-\sum_{A>0}w_A(\mathbf r),
 \label{eq:partition-weights}
\end{equation}
where $d_A=|\mathbf r-\mathbf R_A|$ and $\beta_A$ are the
normalized Becke weights among the atomic centers~\cite{Becke1988Partition}.
Specifically, $\beta_A=P_A/\sum_{B>0}P_B$, with
\begin{equation}
 P_A=\prod_{B>0,\,B\ne A}\frac{1-f_3(\mu_{AB})}{2},\qquad
 \mu_{AB}=\frac{d_A-d_B}{|\mathbf R_A-\mathbf R_B|},
 \label{eq:becke-cell}
\end{equation}
where $f_3(x)=f(f(f(x)))$ applies $f(x)=(3x-x^3)/2$ three times.
We use the atom-by-atom variant of this partition, Scheme~1 of
ref~\citenum{Gharibnejad2021Quadrature}, in which each atomic weight is
switched off separately.
For an atomic grid of radius $R_A^{\mathrm{grid}}$, \software{Prism} uses
the radial damping function
\begin{equation}
 c_A(d)=1-\left\{1-\exp\left[-\kappa
       \left(\frac{d}{R_A^{\mathrm{grid}}}\right)^{p}\right]\right\}^{q},
 \label{eq:atomic-damping}
\end{equation}
with $p=7$ and $q=10$. At the grid boundary, $c_A\simeq q\,e^{-\kappa}$,
and the prefactor $\kappa=37\geq\ln(q/\delta)$ keeps this residual weight
below $\delta=10^{-15}$.
In the release, $p$, $q$, and $\kappa$ are optional inputs, and
$\kappa=37$ must be given explicitly to reproduce the calculations of
this paper.
With these values, the atomic weight falls from
99\% to 1\% of its Becke value between $0.60\,R_A^{\mathrm{grid}}$ and
$0.79\,R_A^{\mathrm{grid}}$. Figure~\ref{fig:partition-weights} shows
the resulting weights in the molecular plane of pyrazine and of
Mg-porphyrin. Lowering $p$ to four, with the
radii enlarged by 32\% to keep the atomic regions the same size, reduces
the harmonic degree needed to represent the central weight to one part in
$10^6$ from 106 to 76.

We approximate the spatial integral of a scalar function $F(\mathbf r)$ by
\begin{equation}
 \int F(\mathbf r)\,\mathrm d^3r\simeq
 \sum_{A\geq0}\sum_{i\alpha}\omega^A_i\nu^A_\alpha
 w_A(\mathbf x^A_{i\alpha})F(\mathbf x^A_{i\alpha})\,(r^A_i)^2,
 \label{eq:multicenter-rule}
\end{equation}
where $w_A$ are the partition weights in Eq.~(\ref{eq:partition-weights}). The nodes
$\mathbf x^A_{i\alpha}=\mathbf R_A+r^A_i\hat{\mathbf e}^A_\alpha$
combine radial points $r^A_i$ and unit directions $\hat{\mathbf e}^A_\alpha$.
For two-electron integrals, $F(\mathbf r)=\rho_{ab}(\mathbf r)V_{cd}(\mathbf r)$,
where $V_{cd}$ is the Coulomb potential defined in Eq.~(\ref{eq:pair-potential}).
The factor $(r^A_i)^2$ is the radial Jacobian. The radial weights
$\omega^A_i$ use composite Gauss--Legendre rules with B-spline-knot and
nuclear-distance breakpoints. The Lebedev weights $\nu^A_\alpha$ (ref~\citenum{Lebedev1999Quadrature}) sum to $4\pi$.

For a symmetry-allowed two-electron integral, grids related by a
molecular symmetry operation contribute equally if their quadratures
match. \software{Prism} sums over one grid from each such set, weighted
by the number of grids it represents. The same symmetry can reduce the
number of points needed on a single grid. For example, on a grid centered
in a molecular mirror plane, two points related by reflection give the
same integrand, so one value suffices for both.
Section~\ref{sec:symmetry-cost} reports the resulting savings.

\subsection{\label{sec:two-electron-method}Two-electron evaluation through pair potentials}

We form the pair densities $\rho_{ab}$ and $\rho_{cd}$ in the intermediate
basis of Sec.~\ref{sec:integral-definitions}.
Their Coulomb potentials and the corresponding two-electron integrals are
\begin{equation}
 V_{cd}(\mathbf r)=\int\frac{\rho_{cd}(\mathbf r^{'})}
 {|\mathbf r-\mathbf r^{'}|}\,\mathrm d^3r^{'},
 \label{eq:pair-potential}
\end{equation}
\begin{equation}
 (ab|cd)=\int\rho_{ab}(\mathbf r)V_{cd}(\mathbf r)\,\mathrm d^3r.
 \label{eq:pair-integral}
\end{equation}
The classes $(GG|GG)$, $(BG|GG)$, and $(BB|GG)$ share the Gaussian-pair
potentials $V_{cd}$ generated by $\rho_{cd}=g_cg_d$. We evaluate these
potentials analytically using Hermite expansions and Boys functions~\cite{McMurchie1978Integrals,Helgaker2000Book},
contracting the atomic-basis contributions into molecular-orbital pairs
at each grid point.
Since the molecular orbitals are typically far fewer than the atomic
basis functions, this contraction greatly reduces the number of pair
potentials that are subsequently integrated against the densities. For
Mg-porphyrin (Sec.~\ref{sec:mg-porphyrin}), 86 orbitals replace 922
atomic functions, which lowers the number of pairs by two orders of
magnitude.
We then integrate $V_{cd}$ against the $GG$, $BG$, or
$BB$ density $\rho_{ab}$ according to Eq.~(\ref{eq:pair-integral}), using
the quadrature in Eq.~(\ref{eq:multicenter-rule}).
The $(BB|GG)$ class uses Gaunt reduction of harmonic products and omits
B-spline pairs with disjoint support, whose density is identically zero.
Such pairs are the majority, so that evaluating the integrals in the
primitive B-spline basis offers a considerable advantage.

For $(BG|BG)$ with overlapping B-spline supports, we construct the potential
in Eq.~(\ref{eq:pair-potential}) from the partitioned density
$\rho_{cd}=\sum_A\rho^A_{cd}$, where $\rho^A_{cd}=w_A\rho_{cd}$. By linearity,
$V_{cd}=\sum_AV^A_{cd}$, where $V^A_{cd}$ is the Coulomb potential of
$\rho^A_{cd}$ and the sums include the central grid.
As in the multicenter Poisson scheme of Becke and
Dickson~\cite{Becke1988Poisson}, we expand each partitioned density
$\rho_{cd}^A$ in real spherical harmonics about
$\mathbf R_A$, retaining angular momenta through $L_A$. The radial
density coefficients are
\begin{equation}
 \rho^A_{cd,LM}(r)=\int X_{LM}(\hat{\mathbf e})\,
 \rho^A_{cd}(\mathbf R_A+r\hat{\mathbf e})\,
 \mathrm d\Omega,
 \label{eq:source-projection}
\end{equation}
evaluated by Lebedev quadrature, where $r$ is the distance from $\mathbf R_A$.
The expansion cutoff $L_A$ is separate from the Lebedev quadrature rule.
At symmetry-related points on the same grid, $X_{LM}$ has the same
magnitude. In Eq.~\eqref{eq:source-projection}, \software{Prism} groups
these points and combines their density values with the appropriate signs.

From each density coefficient $\rho^A_{cd,LM}$ in
Eq.~(\ref{eq:source-projection}), we calculate the corresponding radial
coefficient $v^A_{cd,LM}$ of the potential $V^A_{cd}$.
We solve Poisson's equation, $\nabla^2V^A_{cd}=-4\pi\rho^A_{cd}$,
for each $(L,M)$ using its radial integral solution, regular at the
center and vanishing at infinity,
\begin{equation}
 \begin{array}{rl}
 \displaystyle v^A_{cd,LM}(r)=\frac{4\pi}{2L+1}
 \bigg[&\displaystyle r^{-L-1}\int_0^r
           s^{L+2}\rho^A_{cd,LM}(s)\,\mathrm ds\\[5pt]
       &\displaystyle{}+r^L\int_r^{R_A^{\mathrm{grid}}}
           s^{1-L}\rho^A_{cd,LM}(s)\,\mathrm ds\bigg],
 \end{array}
 \label{eq:radial-poisson}
\end{equation}
for $0<r\leq R_A^{\mathrm{grid}}$. The partitioned density $\rho^A_{cd}$
is neglected beyond the grid radius $R_A^{\mathrm{grid}}$.
We evaluate this integral solution numerically by Gauss--Legendre
quadrature, accumulating the first integral outward and the second inward
on panels split at the potential evaluation radii.
The resulting coefficients reconstruct the potential generated by
$\rho^A_{cd}$ as
\begin{equation}
 V^A_{cd}(\mathbf R_A+r\hat{\mathbf e})\simeq
 \sum_{L=0}^{L_A}\sum_{M=-L}^{L}v^A_{cd,LM}(r)
 X_{LM}(\hat{\mathbf e}).
 \label{eq:local-potential}
\end{equation}

To obtain $(ab|cd)$ from Eq.~(\ref{eq:pair-integral}), we use
$V_{cd}=\sum_AV^A_{cd}$ with the potentials from Eq.~(\ref{eq:local-potential}).
We partition $\rho_{ab}$ in the same way, so each ordered grid pair
$(A,B)$ contributes the integral of
$w_B\rho_{ab}V^A_{cd}$ on grid $B$.
For $A=B$, angular orthogonality reduces this integral to radial integrals
between matching $(L,M)$ components. For $A\ne B$, we evaluate
Eq.~(\ref{eq:local-potential}) at the points of grid $B$, using radial
Lagrange interpolation on up to nine samples, and integrate
$\rho_{ab}V^A_{cd}$ with the grid-$B$ term of
Eq.~(\ref{eq:multicenter-rule}). Below the first sample and beyond the last,
$r^L$ and $r^{-L-1}$ continuations are anchored at the respective endpoints.

For a given $V^A_{cd}$, symmetry can also reduce the sum over grids $B$.
If a molecular symmetry operation maps one grid $B$ onto another while
leaving $A$ in place, their contributions to the integral are equal.
When the operation leaves both centers in place, it relates points
within grid $B$, as in Sec.~\ref{sec:multicenter-quadrature}.

For $BG$ densities on disjoint concentric shells, we use unpartitioned
harmonic expansions about the common origin, a route we refer to as the
fast path. The Laplace expansion of the
Coulomb kernel $1/|\mathbf r-\mathbf r^{'}|$ in
Eq.~(\ref{eq:coulomb-integral}) separates the radial integrations.
Labeling the inner pair $ab$ and the outer pair $cd$, we obtain
\begin{equation}
 (ab|cd)\simeq\sum_{L=0}^{L_f}\sum_{M=-L}^{L}
       \frac{4\pi}{2L+1}\,q^{\mathrm{in}}_{ab,LM}p^{\mathrm{out}}_{cd,LM},
 \label{eq:separated-moments}
\end{equation}
where the inner and outer moments are
\begin{equation}
 q^{\mathrm{in}}_{ab,LM}=\int s^{L+2}\rho_{ab,LM}(s)\,\mathrm ds,
 \label{eq:inner-moment}
\end{equation}
\begin{equation}
 p^{\mathrm{out}}_{cd,LM}=\int s^{1-L}\rho_{cd,LM}(s)\,\mathrm ds.
 \label{eq:outer-moment}
\end{equation}
The radial integrals in Eqs.~(\ref{eq:inner-moment}) and~(\ref{eq:outer-moment})
run over the respective supports.
Here $\rho_{ab,LM}$ and $\rho_{cd,LM}$
are harmonic coefficients of the unpartitioned pair densities.
The factorization avoids grid
transfer but requires converged numerical moments and a cutoff $L_f$
chosen by support separation, particularly for touching shells.

\subsection{\label{sec:hybrid-transform}Final transformation and accuracy controls}

We transform the two-electron integrals from the intermediate basis
$\{g_a,b_p\}$ into the final hybrid basis $\{g_a,h_i\}$ of
Sec.~\ref{sec:method-basis} to obtain the integrals supplied by
\software{Prism}. For target orbitals $g_a,g_b$, substituting
Eq.~(\ref{eq:hybrid-basis}) expresses one such final integral in terms of
the intermediate integrals,
\begin{equation}
 \begin{array}{rl}
 (h_i g_a|h_j g_b)={}&\displaystyle
 \sum_{pq}T_{pi}T_{qj}(b_pg_a|b_qg_b)\\[5pt]
 &\displaystyle{}+\sum_{pc}T_{pi}U_{cj}(b_pg_a|g_cg_b)\\[5pt]
 &\displaystyle{}+\sum_{cq}U_{ci}T_{qj}(g_cg_a|b_qg_b)\\[5pt]
 &\displaystyle{}+\sum_{cd}U_{ci}U_{dj}(g_cg_a|g_dg_b).
 \end{array}
 \label{eq:late-transform}
\end{equation}
The other output classes are obtained analogously, subject to the
target-space restriction in Sec.~\ref{sec:integral-definitions}.

Basis convergence depends on the Gaussian space, B-spline knots, order,
radius, and $\ell_B$, together with the orthogonalization thresholds.
At fixed basis, integral convergence requires adequate radial meshes,
Lebedev rules, auxiliary ranks $L_A,L_f$, and integration domains.
Angular quadrature must resolve density--harmonic products, while grid
transfer introduces interpolation error. Screening during evaluation
neglects small contributions, while output screening omits final integrals
below a threshold.
These numerical errors should be converged before assessing the orbital
basis. User-adjustable controls are described in Appendix~\ref{sec:codebase}.

\section{\label{sec:physics-tests}Accuracy and convergence of photoionization and scattering observables}

In this section, we assess \software{Prism} through photoionization and
 electron-scattering observables calculated with \software{Astra}.

The calculations follow a common workflow.
Initial Hartree--Fock (HF)
molecular orbitals are generated with \software{Dalton}~\cite{Aidas2014Dalton} and may then be
optimized with \software{Lucia}~\cite{Olsen2000LUCIA} by a multiconfigurational self-consistent-field
(MCSCF) calculation within a specified complete active space (CAS).
\software{Lucia} then computes the $N$-electron target states by
complete-active-space configuration interaction (CASCI)~\cite{Olsen1988CI}
and their transition density matrices. \software{Astra} combines these matrices with one- and
two-electron integrals in the hybrid Gaussian--B-spline basis, imported from
either \software{Prism} or \software{GBTOlib}, to construct the close-coupling
Hamiltonian and dipole matrices~\cite{Randazzo2023ASTRA}.
Diagonalizing the Hamiltonian for each relevant total spin and spatial
symmetry of the $(N+1)$-electron system provides the states used in
subsequent photoionization and scattering calculations.

The pyrazine, displaced-atom, and porphyrin production calculations used
the fast path for $(BG|BG)$ integrals (Sec.~\ref{sec:two-electron-method})
with the default settings
\code{fp_lmax_touch=fp_lmax_near=fp_lmax_far=20}
and \code{fp_leb_rule=53} in \code{calculation.inp}.

We first compare \software{Prism} and \software{GBTOlib} within the same
\software{Astra} photoionization model for pyrazine, then examine
quadrature and continuum-basis convergence. Displaced-atom tests clarify
the role of Gaussian orbitals in representing the continuum near
off-center nuclei.
In H$_2^+$, the agreement between the length and velocity gauges
tests the hybrid basis and the one-electron integrals in the absence of
electron correlation.
For H$_2$, we test gauge agreement in correlated
photoionization and compare our electron-scattering results with
independent calculations and experiment. Finally, Mg-porphyrin illustrates the
molecular sizes accessible with \software{Prism} and the cost of further
model refinement. Computational timings and memory requirements are
examined in Sec.~\ref{sec:technical-capabilities}.

\subsection{\label{sec:pyrazine}Valence photoionization of pyrazine}

\begin{figure}[tbp]
    \centering
    \includegraphics{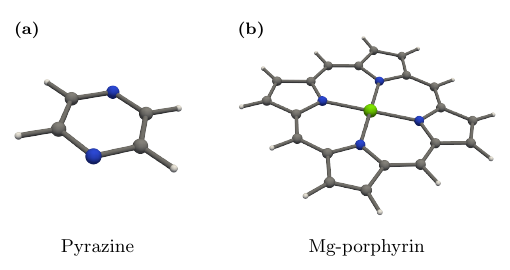}
    \caption{Molecular structures of (a) pyrazine and (b) Mg-porphyrin,
    visualized with MoldenViz~\cite{FariaMoldenViz}. Carbon, hydrogen, nitrogen,
    and magnesium are shown in gray, light gray, blue, and green,
    respectively. The structures are scaled independently.}
    \label{fig:molecular-structures}
\end{figure}

Pyrazine, whose valence photoionization has been studied experimentally
and theoretically~\cite{Suzuki2008Pyrazine,Holland2011Pyrazine,Borras2024XCHEM}, provides a ten-atom molecular
test case. Its structure is shown in
Fig.~\ref{fig:molecular-structures}(a). We directly compare
\software{Prism} and \software{GBTOlib}~4 integrals in the
\software{Astra} workflow described above.
The molecule lies in the $yz$ plane, with N at $(0,0,\pm2.6714)$,
C at $(0,\pm2.1361,\pm1.3157)$, and H at $(0,\pm3.8951,\pm2.3599)$~bohr,
and is treated in $D_{2h}$ symmetry. All pyrazine calculations presented
here use a close-coupling model with the four lowest ionic states,
${}^2B_{1g}$, ${}^2A_g$, ${}^2B_{1u}$, and ${}^2B_{2g}$.
For Dunning's cc-pVTZ (TZ) Gaussian basis~\cite{Dunning1989Basis}
used in the initial comparison, their thresholds lie at 0 eV, 1.417 eV,
1.854 eV, and 2.090 eV ($1\,\mathrm{eV}=1.602176634\times10^{-19}\,\mathrm{J}$) relative to the lowest threshold, respectively.
We keep this target-state space fixed throughout the comparisons.
Convergence with respect to the number of ionic states or the orbital
configuration space is outside the scope of this integral-library study.

The molecular orbitals were optimized by MCSCF for the neutral ground
state with ten electrons in thirteen active orbitals and the sixteen
lowest orbitals kept doubly occupied, and the ionic states were computed
by CASCI with nine electrons in the same active space.
These 29 Gaussian molecular
orbitals were retained in the hybrid basis, with no additional virtual orbitals.

The continuum basis used radial B-splines of order seven, constructed
from 34 equally spaced nodes between 0 and 15 bohr, with angular
momenta up to $\ell_B=4$. We examine higher $\ell_B$ below.
In \software{Astra}, the radial basis was
continued to 150 bohr, where the photoelectron wave functions were matched to the asymptotic
 solution~\cite{Marante2026SurfaceMatching}.

For the initial comparison with \software{GBTOlib}~4, we used method~1
(\code{mixed_ints_method=1}), the faster of the two methods we tested.
It evaluates the mixed
Gaussian--B-spline integrals using Legendre expansions of the Coulomb
potentials and radial quadrature~\cite{Masin2026GBTOlib}.
The Legendre cutoffs were 150 for the one-electron nuclear-attraction
integrals and 20 for the two-electron integrals. The radial quadrature
interval parameter \code{delta_r1} was 0.2~bohr.
For \software{Prism}, we used the \emph{production} integration grids listed in
Table~\ref{tab:pyrazine-grids}. The convergence study discussed below identifies these settings as a good
compromise between accuracy and computational cost.

\begin{figure}[tbp]
    \centering
    \includegraphics{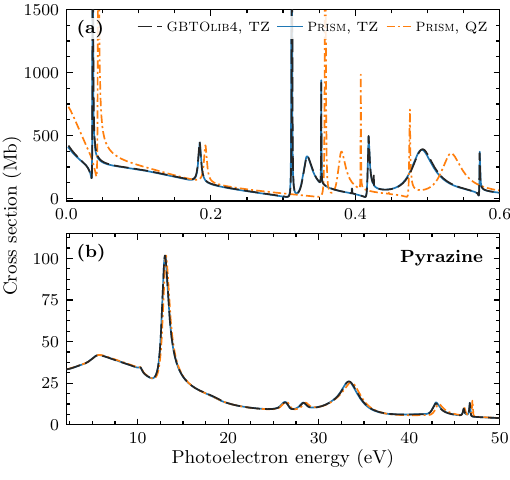}
    \caption{\label{fig:pyrazine-validation}
    Total photoionization cross sections of pyrazine in megabarns
    ($1\,\mathrm{Mb}=10^{-22}\,\mathrm{m}^2$) at
    $\ell_B=4$ in length gauge. With the cc-pVTZ (TZ) basis, the black
    dashed curve uses \software{GBTOlib}~4 method~1 with Legendre cutoffs
    of 150 and 20, and the blue solid curve uses \software{Prism} production
    grids. The orange dash-dotted curve uses
    \software{Prism} with cc-pVQZ (QZ). Photoelectron energy is measured
    from the lowest ionic threshold. Panel (a) shows the first 0.6 eV
    above this threshold, and panel (b) shows the region above the
    highest included threshold.
    }
\end{figure}

Figure~\ref{fig:pyrazine-validation} compares the total length-gauge
photoionization cross sections, summed over the four ionic channels,
in energy regions above the lowest and highest ionic thresholds.
All pyrazine spectra use photoelectron energies relative to the lowest
ionic threshold, separating resonance shifts from differences in the
neutral-state energy obtained by diagonalizing the Hamiltonian with each
integral library. The TZ calculations shared identical target-state data
and ionic energies.

With the TZ basis, the \software{Prism} initial-state energy on the
production grids was 0.011~meV below the value obtained with the
reference grids of Table~\ref{tab:pyrazine-grids}. With \software{GBTOlib}
method~1, the energy was 10.4~meV below this reference. Raising the
one- and two-electron Legendre cutoffs to 160 and 25 reduced the
difference to 2.8~meV. \software{GBTOlib} method~3
(\code{mixed_ints_method=3}) evaluates the mixed nuclear-attraction,
$(BG|GG)$, and $(BB|GG)$ integrals semianalytically. With a Legendre
cutoff of 20 for $(BG|BG)$, the resulting initial-state energy was
within 0.004~meV of the value obtained on the \software{Prism} reference grids.
We therefore attribute the difference obtained with method~1 to
slow convergence of the single-center Legendre expansion, which has
difficulty resolving the compact core orbitals of the off-center atoms.

The narrow peaks in Fig.~\ref{fig:pyrazine-validation}(a) arise from
autoionizing states converging to the higher ionic thresholds.
The two TZ curves in the figure reproduce this resonance pattern very closely, but small
position shifts can produce large pointwise relative differences.
Over the 2625 common energies from 0.003 to 0.6~eV, the median
relative difference is 2\%, whereas the maximum is 270\% near
0.3124 eV, using the \software{Prism} cross section as the reference.
The nearby sampled resonance maxima differ in position by 0.4 meV.
The cross sections integrated over this energy interval differ by only
1.5\%, despite the large pointwise differences near shifted peaks.
Relative to the same \software{Prism} production result, the difference in
the integrated cross section fell to 0.57\% for \software{GBTOlib} method~1
with the higher Legendre cutoffs and to 0.04\% for method~3.
Above the highest ionic threshold, the two TZ curves in
Fig.~\ref{fig:pyrazine-validation}(b) differ pointwise by at most 6\%.
We discuss the origin of the broader peaks in this window below.
Over (2.12--50)~eV, the integrated cross section from \software{GBTOlib}
method~1 was 0.06\% above the \software{Prism} production value with the
original cutoffs and 0.01\% below it with the higher cutoffs. The
method~3 value was 0.09\% below it.
The \software{GBTOlib} and \software{Prism} results are in excellent
agreement. Since the Gaussian and B-spline bases, ionic states,
and subsequent \software{Astra} settings were identical, this comparison
directly tests \software{Prism} integral evaluation in a multichannel
photoionization calculation.
On our workstation, \software{Prism} computed the integrals on the
production grids in 74 seconds on 64 threads, with a peak memory use of
19~GiB. With the reference grids, it took 26~minutes on 15 threads and
used 30~GiB. On the same workstation, \software{GBTOlib}~4 method~1
with cutoffs of 150 and 20 took 7~hours 24~minutes on 64 threads and
used 692~GiB. For method~1 with cutoffs of 160 and 25 and for method~3,
we distributed each calculation over four nodes of the UCF Stokes
cluster to meet its memory requirements. The different hardware precludes a direct comparison
with the workstation timings. On Stokes, method~3 used less memory
but took roughly ten times as long as method~1 for pyrazine.
Section~\ref{sec:basis-cost} gives
 further performance details for \software{Prism}.

The additional curve in Fig.~\ref{fig:pyrazine-validation}, obtained with
\software{Prism} and the cc-pVQZ (QZ) basis~\cite{Dunning1989Basis}, shows
how the cross section itself depends on the Gaussian basis.
This calculation retained the same active space and number
of Gaussian molecular orbitals.
The broad peaks in Fig.~\ref{fig:pyrazine-validation}(b) remain
similar, whereas the autoionizing resonances in panel (a) shift by far
more than the 0.4~meV that separates the two libraries. A Gaussian
basis larger than TZ is therefore needed to converge the resonance
positions. With \software{Prism}, the QZ integrals took 101~seconds and
19~GiB, compared with 74~seconds for TZ (Table~\ref{tab:basis-cost}).
Given the cost of the TZ calculation with \software{GBTOlib}, we did
not repeat it with the QZ basis, which contains nearly twice as many
atomic functions (450 in QZ and 236 in TZ).
We use the QZ basis for the quadrature convergence study of \software{Prism} that follows.

Some integrals have little influence on the physical states and observables and can
tolerate larger numerical errors. Requiring uniformly high accuracy for
all integrals can therefore add unnecessary computational cost. We instead judge
integral accuracy by comparing cross sections from tight reference grids and less
costly settings at fixed basis and target-state space.

\begin{table}[tbp]
    \caption{\label{tab:pyrazine-grids}
    Production and reference integration grids for pyrazine, with \code{grids.inp}
    keys in parentheses. Radius (\code{radius}) and the radial resolution
    parameter $h$ (\code{radial_spacing}) are in bohr. $J$ is the Lebedev
    rule (\code{lebedev_rule}), and $L_A$ is the potential cutoff
    (\code{potential_lmax}). \emph{Aux. origin} labels an auxiliary atomic grid at the
    coordinate origin (see text).
     }
    \centering
    \small
    \setlength{\tabcolsep}{3pt}
    \begin{tabularx}{\columnwidth}{@{}l*{4}{>{\centering\arraybackslash}X}>{\raggedleft\arraybackslash}X@{}}
        \toprule
        Grid & Radius & $h$ & $J$ & $L_A$ & Note \\
        \midrule
        \multicolumn{6}{@{}l}{Production} \\
        Central & 15 & 0.10 & 35 & 18 & 1 grid \\
        C, N & 3 & 0.02 & 17 & 12 & 6 grids \\
        H & 5 & 0.08 & 17 & 12 & 4 grids \\
        \midrule
        \multicolumn{6}{@{}l}{Reference ($\ell_B=4$)} \\
        Central & 15 & 0.07 & 53 & 40 & 1 grid \\
        C, N & 3.5 & 0.015 & 35 & 30 & 6 grids \\
        H & 4.5 & 0.06 & 35 & 30 & 4 grids \\
        Aux. origin & 1 & 0.07 & 35 & 30 & 1 grid \\
        \bottomrule
    \end{tabularx}
\end{table}

\begin{figure}[tbp]
    \centering
    \includegraphics{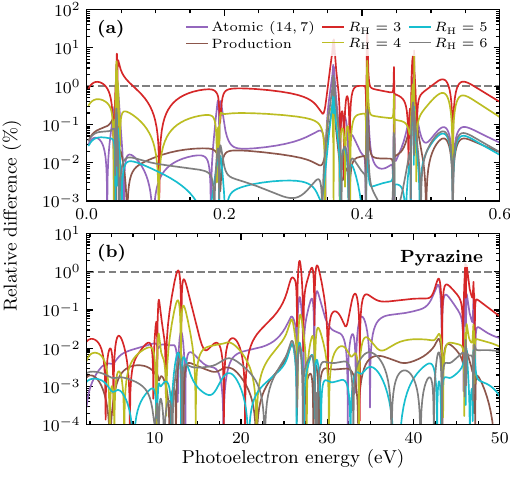}
    \caption{\label{fig:pyrazine-quadrature}
    Pointwise relative differences in the total photoionization cross
    sections of pyrazine at $\ell_B=4$ in length gauge, using
    \software{Prism} integrals with the QZ basis. Selected grids are
    compared with the reference grids in Table~\ref{tab:pyrazine-grids}.
    Photoelectron energy is measured from the lowest ionic threshold.
    Panel (a) shows the first 0.6 eV above this threshold, and panel (b)
    shows the region above the highest included threshold.
    The dashed gray lines mark a 1\% difference.
    The $R_{\mathrm H}$ curves vary only the H radius (3, 4, 5, and 6 bohr)
    at fixed angular settings. Atomic $(14,7)$ denotes Lebedev rule 14 and
    potential cutoff 7 on all C, N, and H grids. The remaining settings
    are given in the text.}
\end{figure}

For pyrazine, we used a central grid of radius 15 bohr at the center of
mass and one atomic grid on each of the ten atoms, with identical settings
on symmetry-equivalent atoms. With the QZ basis and $\ell_B=4$, we tested
radial resolution, atomic radii, central and atomic angular rules,
potential cutoffs, and the treatment of the B-spline origin, keeping the
molecular orbitals and target-state space fixed. 

The atomic grids resolve the nuclear regions, while the central grid
integrates the contribution assigned by the complementary weight in
Eq.~\eqref{eq:partition-weights}.
The radial parameter $h$ sets the number of Gauss--Legendre points within
each panel rather than a uniform point separation (Appendix~\ref{sec:inputs}).
The compact C and N core orbitals required finer radial resolution than
hydrogen. We found $h=0.02$ bohr on C and N and $h=0.08$ bohr on H
sufficient for the cross sections considered here. The central grid
allowed $h=0.1$ bohr.
We checked these choices against calculations with tighter radial settings.
The displaced-atom tests in Sec.~\ref{sec:offcenter-atoms} examine radial
resolution further, including heavier atoms. Both mixed one-electron
controls, \code{one_el_points_per_region} and
\code{nuclear_u_points_per_interval}, were kept at their default of 140.

Atomic radii and angular settings are coupled through the partition
weights. Increasing an atomic radius reduces the contribution assigned
to the central grid but can require finer atomic angular quadrature.
This interplay is analogous to the smooth overset-grid patch construction
of Liu et al.~\cite{Liu2025Overset}, where the central grid represents the
remainder after subtracting the atomic contributions, including the
remainder from their truncated partial-wave expansions. In
\software{Prism}, the partition is fixed by the weights and does not
transfer atomic quadrature errors to the central grid. Each atomic grid
must resolve its assigned integrand, particularly where its weight is
close to unity. The radial damping factor in
Eq.~\eqref{eq:atomic-damping} remains close to unity up to approximately
$0.6R_A^{\mathrm{grid}}$, while the Becke factors distribute the weight
among neighboring atoms.

The angular controls have distinct roles. Lebedev rule $J$
integrates spherical harmonics through degree $2J+1$ exactly, whereas
$L_A$ truncates the local potential expansion. On the atomic grids,
neither is directly comparable to the overset-grid partial-wave cutoffs
of the wave function, although the central-grid requirements are more
closely related (Sec.~\ref{sec:offcenter-atoms}).
They also differ from the physical B-spline cutoff $\ell_B$, which
controls the continuum electron's asymptotic partial-wave channels.

The treatment of the coordinate origin can require some care because the
central grid receives only the complementary weight $w_0=1-\sum_{A>0}w_A$. If no
atomic grid is placed at the origin and off-center atomic grids
carry substantial weight near the origin, the off-center grids must
resolve the localized behavior of the innermost B-splines about a
different center. For
$\ell=0$, the first retained radial factor $B_n(r)/r$ is finite at the
origin with a nonzero radial derivative, producing a cusp. 
For $\ell=1$, the basis function is smooth to leading order, so the
nonsmooth behavior at the origin is weaker.
Viewed from an off-center grid, these features occupy a narrower angular
region as its distance from the origin increases and can require finer
quadrature, with potentially nonmonotonic convergence. In our H$_2$ and
O$_2$ tests (not shown), $(J,L_A)=(14,14)$ was sufficient despite the overlap,
whereas pyrazine with C/N grid radii of 3.5 bohr required tighter angular
settings. In general, it is preferable to limit the off-center atomic
weight near the origin by reducing the atomic radii or adding an
auxiliary atomic grid at the origin. Both the auxiliary grid and smaller C/N grids gave
accurate results for pyrazine. The latter were less computationally costly,
so we selected C/N radii of 3 bohr, for which the origin lies in the
strongly damped tails of their weights. The auxiliary grid added no
Gaussian functions and was used in the reference calculation. 

We now quantify how the grid choices affect the cross sections at
$\ell_B=4$. Table~\ref{tab:pyrazine-grids} compares the tight radial and
angular settings of the reference with the less costly production
settings selected from these tests and used in
Fig.~\ref{fig:pyrazine-validation}. For cross sections at common
photoelectron energies $\varepsilon$, we use the pointwise relative
difference $|\sigma-\sigma_{\mathrm{ref}}|/|\sigma_{\mathrm{ref}}|$
and the relative area difference
$D_W=|S_W-S_{W,\mathrm{ref}}|/|S_{W,\mathrm{ref}}|$, where
$S_W=\int_W\sigma\,d\varepsilon$. Each spectrum was integrated separately
with the trapezoidal rule over the sampled energies in
$W_{\mathrm{res}}=[0.003,0.6]$ eV and $W_{\mathrm{high}}=[2.12,50]$ eV, measured from
the lowest ionic threshold. The highest included threshold with the QZ
basis is at 2.099 eV, just below $W_{\mathrm{high}}$. We also compare the initial-state
energies through $\Delta E_0=E_0-E_{0,\mathrm{ref}}$.

To quantify the effect of insufficient atomic angular resolution, we
compare coarse and refined atomic settings at fixed fine central
quadrature. The curve labeled Atomic $(14,7)$ in
Fig.~\ref{fig:pyrazine-quadrature} used $(J,L_A)=(14,7)$ on all atoms,
with central settings $(53,27)$. Radial parameters and C/N radii match
the production values, but the H radius is 4.5 rather than 5 bohr.
Despite this fine central grid, the maximum pointwise difference above
the highest ionic threshold, (2.12--50)~eV, is $0.5\%$. Increasing only
the atomic rules and cutoffs to $(20,12)$ reduced this difference to
$0.02\%$ in a separate calculation not shown in the figure. The same
refinement reduced the magnitude of the initial-state energy difference
from $0.38$ meV to $0.0006$ meV, with both energies below the reference. The production grids achieved a comparable $0.02\%$ with intermediate atomic settings
$(17,12)$, a coarser central grid, and the larger H radius. Thus atomic
angular resolution remains important even with a fine central grid.

\begin{figure}[tbp]
    \centering
    \includegraphics{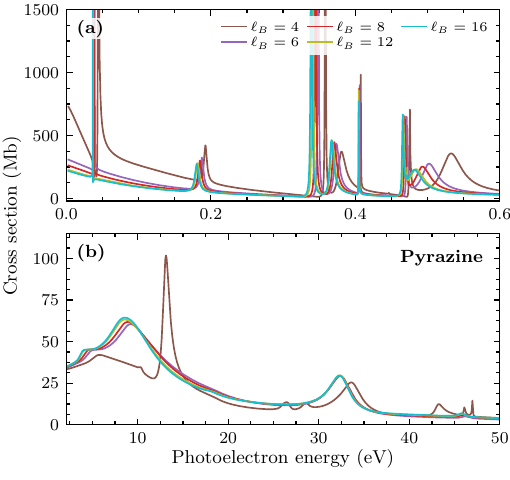}
    \caption{\label{fig:pyrazine-angular}
    Total photoionization cross sections of pyrazine at maximum photoelectron
    angular momentum $\ell_B=4,6,8,12,16$ in length gauge. All curves use
    \software{Prism} integrals with the cc-pVQZ basis and the production
    grids in Table~\ref{tab:pyrazine-grids}. Photoelectron energy is
    measured from the lowest ionic threshold. Panel (a) shows the first
    0.6 eV above this threshold, and panel (b) shows the region above the
    highest included threshold.}
\end{figure}

Next, we vary only the H radius in Fig.~\ref{fig:pyrazine-quadrature}.
All other parameters have their production values except the central
angular settings, which are $(38,19)$ rather than $(35,18)$.
Increasing the H radius from 3 to 4 to 5 bohr reduced the maximum
pointwise difference above the highest ionic threshold, (2.12--50)~eV,
from about $2\%$ to $0.2\%$ and $0.01\%$, respectively. Increasing the
radius further to 6 bohr raised this difference slightly, to $0.02\%$.
In the resonance window, the maximum rose from $0.6\%$ at 5 bohr to
$2\%$ at 6 bohr. The initial-state energy differences were $+0.06$ meV,
$+0.01$ meV, $-0.02$ meV, and $-0.07$ meV for H radii of 3 bohr, 4 bohr, 5 bohr, and 6 bohr,
respectively. Thus larger atomic coverage alone is not a systematic
refinement at fixed angular settings. A radius of 5 bohr
provided a useful balance: it also allowed the central angular settings
to be reduced to the production values without appreciable loss of
accuracy. With the smaller H radius of 4.5 bohr, this reduction
worsened agreement.

For the production grids, the maximum pointwise difference in $W_{\mathrm{high}}$ was
$0.02\%$, while the integrated cross sections differed by $0.0003\%$
in $W_{\mathrm{high}}$ and $0.015\%$ in $W_{\mathrm{res}}$. The initial-state energy
was $0.02$ meV lower than the reference value. 
The \software{Prism} integral calculation
with the production grids took about 6 minutes on eight OpenMP threads,
compared with 36 minutes for the reference, a sixfold reduction in elapsed
time. 

The calculations presented up to now have all used the maximum
 continuum partial-wave angular momentum $\ell_B=4$.
A simple semiclassical argument relates angular momentum to the impact
parameter $b$ through $\ell\simeq kb$, where $k$ is the electron momentum.
Taking $b$ comparable to the molecular radius $R$ gives the estimate
$\ell_B\simeq kR$. With $R=4.55$ bohr, the distance of the outermost
H atoms from the origin, this estimate gives $\ell_B\simeq4,6,7$ at
photoelectron energies of 10 eV, 20 eV, and 30 eV, respectively.

Figure~\ref{fig:pyrazine-angular} shows that $\ell_B=4$ is insufficient
even near threshold, where the semiclassical estimate alone would allow an
even smaller value.
In the lower energy window [panel (a)], both the resonance
positions and the background cross section change markedly as $\ell_B$
increases from 4 to 6. Above the highest ionic threshold, the prominent sharp peaks at $\ell_B=4$
disappear at $\ell_B=6$, indicating that they are spurious resonances
caused by the restricted angular basis. Two broad peaks persist at larger
$\ell_B$ and may be physical shape resonances. The lower of these broad
maxima moves from about 9.2 eV at $\ell_B=6$ to 8.6 eV at $\ell_B=12,16$.
The resonance positions in Fig.~\ref{fig:pyrazine-angular}(a) converge
slowly with increasing $\ell_B$, as the single-center expansion gradually
improves the continuum basis near the off-center atoms. We examine this
effect in detail in
Sec.~\ref{sec:offcenter-atoms}.

The efficiency of \software{Prism} makes larger angular spaces accessible,
which opens a path toward strong-field multichannel photoionization
calculations for larger molecules, where intense infrared fields lead
to absorption of many photons and thus population of higher partial waves.
Here we extended the
calculation to $\ell_B=16$, for which the \software{Prism} integral
calculation took about 60 minutes on 32 OpenMP threads
(Sec.~\ref{sec:technical-capabilities}).

We used the same production grids throughout this angular-cutoff sequence.
Checks with tighter reference grids at $\ell_B=8,12,16$ gave good
agreement for the resolved cross sections. The initial-state energies
obtained with the production grids were $0.04$ meV, $0.08$ meV, and $0.11$ meV
below their respective reference values. These comparisons support the
accuracy of the production grids throughout the tested $\ell_B$ range.
The displaced-atom tests in Sec.~\ref{sec:offcenter-atoms} illustrate
cases where increasing $\ell_B$ requires tighter quadrature.

\subsection{\label{sec:offcenter-atoms}Photoionization of displaced atoms}
Representing the continuum near nuclei displaced from the B-spline
origin requires resolving nuclear cusps, for which single-center
expansions converge slowly. For example, Greenman et al.~\cite{Greenman2017Overset}
found that single-center Schwinger calculations with \software{Epolyscat}
for electron scattering from CF$_4$ were not fully converged even at a
partial-wave cutoff of $\ell_{\max}=200$.

The overset-grid methods of
refs~\citenum{Greenman2017Overset,Marante2020CoreIonization,Liu2025Overset}
address this slow convergence by representing the continuum wave function
on both central and atomic grids,
which provides local flexibility near each nucleus at the cost of a
numerical basis on every atomic grid. An established and more
economical alternative, used in molecular $R$-matrix calculations, is to
augment the continuum with
virtual atom-centered Gaussian
orbitals~\cite{Tennyson1996Rydberg,Masin2020UKRmol}.
\software{Prism} follows this approach. Its atomic grids serve the
evaluation of the integrals, and the B-spline part of the hybrid basis
remains a single-center expansion. Here we show that a judicious
choice of the virtual orbitals provides the local flexibility needed
for accurate photoionization cross sections, for atoms up to 8~bohr
from the origin, while the B-spline angular cutoff $\ell_B$ is
determined primarily by the partial waves required to reproduce the
asymptotic wave function.

We investigate this interplay using valence photoionization of Ne, Ar,
Kr, and Xe atoms~\cite{Kennedy1972NobleGases}, with the atom displaced along the $z$ axis by a distance $r$
from the B-spline origin. Translating an isolated atom does not change
its physical cross section, so the calculation at $r=0$ provides a
reference.

Except for the MCSCF comparison discussed below, the target states were
constructed from neutral HF orbitals in $C_{2v}$ symmetry. For valence ionization, we included
only the three ionic states obtained by removing one electron from the
outermost occupied $np$ shell, with the remaining orbitals frozen.
We compared hybrid bases retaining only occupied Gaussian orbitals with
bases that also retained all virtual orbitals, enlarging the continuum
space without changing the HF target model.
No relativistic effects were included in these simple model calculations.

For Ne, Kr, and Xe valence ionization, the Gaussian bases were
cc-pwCVQZ~\cite{Peterson2002CoreValence}, cc-pVTZ~\cite{Wilson1999Basis}
augmented with four tight uncontracted $d$ functions, and uncontracted
cc-pVTZ-DK3 (ref~\citenum{Bross2014DKBasis}), respectively.
For the main comparisons, we used order-eight radial B-splines with an
inner-region node spacing of 0.5 bohr and an outer extent of 
150 bohr.

\begin{table}[tbp]
    \caption{\label{tab:offcenter-grids}
    Integration grids for the main centered and displaced calculations.
    Radius (\code{radius}) and $h$ (\code{radial_spacing}) are in bohr.
    $J$ denotes the Lebedev rule (\code{lebedev_rule}), and $L_A$ denotes
    \code{potential_lmax} in \code{grids.inp}.}
    \centering
    \small
    \setlength{\tabcolsep}{3pt}
    \begin{tabularx}{\columnwidth}{@{}l*{4}{>{\centering\arraybackslash}X}>{\raggedleft\arraybackslash}X@{}}
        \toprule
        Grid & Radius & $h$ & $J$ & $L_A$ & Note \\
        \midrule
        \multicolumn{6}{@{}l}{Centered atoms ($r=0$)} \\
        Central & 14 & 0.10 & 14 & 14 & All atoms \\
        Atomic & 3.5 & 0.015 & 14 & 14 & Ne \\
        Atomic & 3.5 & 0.010 & 14 & 14 & Ar \\
        Atomic & 3.5 & 0.020 & 14 & 14 & Kr, Xe \\
        \midrule
        \multicolumn{6}{@{}l}{Displaced atoms ($r=3$ bohr)\textsuperscript{a}} \\
        Central & 17 & 0.10 & 35 & 35 & All atoms \\
        Atomic & 3.5 & 0.02 & 20 & 20 & All atoms \\
        \midrule
        \multicolumn{6}{@{}l}{Ar at $r=5$ bohr} \\
        Central & 17 & 0.10 & 38 & 38 & \\
        Atomic & 4.5 & 0.02 & 20 & 20 & \\
        \midrule
        \multicolumn{6}{@{}l}{Ar at $r=8$ bohr} \\
        Central & 20 & 0.10 & 56 & 56 & \\
        Atomic & 4.5 & 0.02 & 26 & 26 & \\
        \bottomrule
    \end{tabularx}
    \par\smallskip
    \parbox{\columnwidth}{\textsuperscript{a}For Ar at $\ell_B=20$, the central
    settings were $(J,L_A)=(41,41)$.}
\end{table}

\begin{figure*}[tbp]
    \centering
    \includegraphics[width=\textwidth]{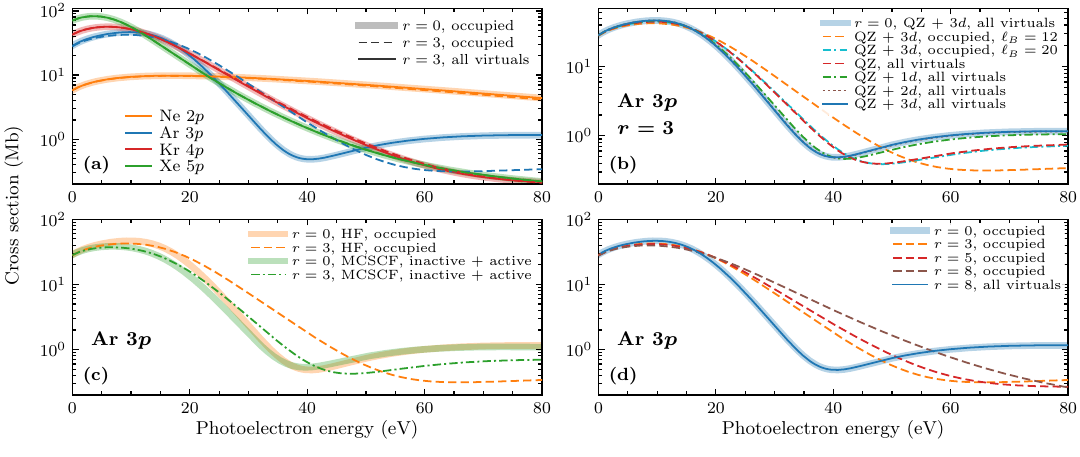}
    \caption{\label{fig:offcenter-atoms}
    Testing the role of atom-centered Gaussian orbitals in photoionization
    of displaced atoms in length gauge.
    Broad translucent curves show
    centered references ($r=0$), with narrower displaced curves drawn over them.
    Panel (a) shows Ne $2p$, Ar $3p$, Kr $4p$, and Xe $5p$ ionization at $r=3$ bohr.
     Color
    identifies the atom. Centered references retain occupied orbitals
    only. Dashed and solid displaced curves retain occupied orbitals
    only and all virtuals, respectively. The bases are cc-pwCVQZ for
    Ne, cc-pVQZ (QZ)
    plus three tight $d$ functions for Ar, cc-pVTZ
    (TZ) with four tight uncontracted $d$ functions for Kr, and
    uncontracted cc-pVTZ-DK3 for Xe.
    Panel (b) compares HF calculations for Ar at $r=3$. The occupied-only
    curves use QZ plus three tight $d$ functions and $\ell_B=12,20$.
    With all virtuals retained and $\ell_B=12$, the QZ basis is augmented
    successively with tight $d$ functions of exponents 4.53, 12.215, and
    32.933 from cc-pwCVQZ (labeled QZ + $1d$, QZ + $2d$, and
    QZ + $3d$, respectively). The centered reference uses QZ plus all three
    functions and retains all virtuals.
    Panel (c) compares occupied-only HF results with MCSCF calculations
    retaining inactive and active $3p,3d$ orbitals. The MCSCF calculations
    use unmodified QZ. The HF curves repeat the occupied-only results
    with unmodified QZ at $r=0$ and QZ plus three tight $d$ functions at
    $r=3$. Each model has its own centered reference.
    Panel (d) shows the HF displacement sequence with QZ plus three tight
    $d$ functions. Dashed curves retain occupied orbitals only at
    $r=3,5,8$, using $\ell_B=12,18,23$, respectively. The solid curve at
    $r=8$ retains all virtuals and uses $\ell_B=25$. The centered
    reference uses unmodified QZ and occupied orbitals only.}
\end{figure*}

By default, \software{Prism} requires a central grid and an atomic grid
even for a single atom at the origin. This separation is computationally
beneficial: the compact atomic grid resolves the tight core orbitals,
allowing a coarser radial quadrature over the larger central domain.
For $np$ photoionization at $r=0$, the dipole-accessible continua have
$s$ and $d$ symmetry, so $\ell_B=2$ suffices. The angular integration
is also simple when the nucleus and B-splines share a center. We used
angular settings $(J,L_A)=(14,14)$ on both grids, where the pair denotes
the Lebedev rule and potential cutoff. Table~\ref{tab:offcenter-grids}
lists the integration grids for the main comparisons. We discuss the
angular-grid checks after presenting the continuum-basis results.

The increasing compactness of core orbitals with nuclear charge might suggest progressively finer
atomic radial quadrature. However, the panel Gauss--Legendre quadrature
converged rapidly for the tested bases.
Reducing the atomic parameter $h$ from 0.02 to 0.005 bohr changed the
initial-state energies by less than $10^{-8}$ hartree for the reference cases. The value
$h=0.02$ corresponds to 25 Gauss points per 0.5-bohr panel. The rapid convergence with increasing point
count results from the exponential convergence of Gauss--Legendre quadrature.
Together with the C and N tests in Sec.~\ref{sec:pyrazine}, these results
support $h=0.02$ for the tested atomic bases through Xe. We used $h=0.02$
for the displaced atoms and $h=0.1$ on the central grid. Both
mixed one-electron quadrature controls were kept at 140.

We considered $r=3$ bohr for Ne, Kr, and Xe, and $r=3,5,8$ bohr
for Ar, which is the most sensitive to the continuum basis, as shown
below. With displaced atoms and partial-wave expansion
around the origin, $s$ and $d$ partial waves are no longer adequate.
The semiclassical relation $\ell\simeq kb$ used for pyrazine
gives the displacement scale $kr$, where $k$ is the photoelectron
momentum. At 80 eV, $kr$ is approximately 7, 12, and 19 for
$r=3,5,8$ bohr. At $r=3$ bohr, we used $\ell_B=12$ for Ne and Ar
and $\ell_B=13$ for Kr and Xe.

We first examine valence photoionization of Ne, Ar, Kr, and Xe with
only the occupied Gaussian orbitals in the hybrid basis.
 Figure~\ref{fig:offcenter-atoms}(a) compares the results
at $r=3$ (dashed lines) with the centered references (broad translucent lines).
 Ne, Kr, and Xe reproduce the
main shape well, although Ne and Kr show visible
differences toward the upper end of the energy window. Ar instead
shows a large shift of its Cooper minimum~\cite{Cooper1962Photoionization}. Its disagreement grows
with displacement, as the occupied-only curves at $r=3,5,8$ bohr in
Fig.~\ref{fig:offcenter-atoms}(d) demonstrate, despite increasing
$\ell_B$ to 12, 18, and 23, respectively.

The asymptotic angular requirement alone does not ensure an adequate
continuum near the displaced nucleus. With occupied orbitals only,
the single-center B-splines must supply the missing local flexibility.
At $r=3$ bohr, increasing $\ell_B$ from 12 to 20 reduced the maximum
pointwise relative difference in length gauge from about $370\%$ to
$110\%$ over (0--80) eV, relative to the centered calculation
 [Fig.~\ref{fig:offcenter-atoms}(b)].
Differences still reached about $50\%$ above 40 eV, so the discrepancy
was not confined to the Cooper minimum. 

The contrast between Ar and the other atoms points to the local
$d$-wave representation. Ne $2p$ ionization has no Cooper minimum and is
less sensitive to the inner part of the outgoing $d$ wave, while Kr and
Xe already contain
compact occupied $d$ orbitals in their Gaussian spaces. Although the
continuum electron cannot occupy these filled orbitals, orthogonalizing
the B-splines to them introduces compact $d$ components into the
B-spline-derived orbitals of Eq.~\eqref{eq:hybrid-basis}. Ar has no
occupied $d$ shell, and its $3p$ Cooper minimum is particularly
sensitive to the inner part of the outgoing $d$ wave. Retaining virtual
orbitals can supply this missing flexibility, provided their Gaussian
basis contains sufficiently tight $d$ functions.

Figure~\ref{fig:offcenter-atoms}(b) shows that adding virtual orbitals
helps but does not recover the reference result if the Gaussian basis lacks
the required local radial flexibility. With all virtuals retained, the
unmodified cc-pVQZ basis~\cite{Woon1993Basis} still gave large displacement errors. We augmented
it successively with three uncontracted $d$ functions of exponents
4.53, 12.215, and 32.933, taken from the core--valence cc-pwCVQZ basis~\cite{Peterson2002CoreValence},
while keeping the original cc-pVQZ contractions unchanged. The maximum
pointwise relative difference in the length-gauge cross section over
(0--80) eV decreased from about $100\%$ to $20\%$, $2\%$, and $0.2\%$.
Each displaced calculation was compared with its own centered reference
using the same Gaussian basis and retained orbitals. Adding the three tight
$d$ functions changes the centered length-gauge cross section by up to
$0.5\%$, which is small but exceeds the final displacement error. The full cc-pwCVQZ
basis also adds tight $s$, $p$, $f$, and $g$ functions, but gave a similar
maximum difference of $0.2\%$. Thus the three additional $d$ functions
account for the improvement relevant to this continuum.
It is not enough, however, to add them to the atomic basis and include
only the occupied orbitals of Ar in the hybrid basis, because these
orbitals have $s$ and $p$ character only. The $d$ functions take effect
when the virtual orbitals, which carry them, are included alongside the
occupied ones.

The virtual orbitals also remove the visible differences of Ne and Kr.
With all virtuals included [solid curves in
Fig.~\ref{fig:offcenter-atoms}(a)], the maximum pointwise relative
difference in length gauge from the centered references of the figure,
over (0--80) eV, drops from $5\%$ to $0.2\%$ for Ne and from $6\%$ to
$0.1\%$ for Kr. For Xe it is below $1\%$ with or without the virtuals.

The preceding tests used HF orbitals, whereas accurate photoionization
models often use correlated MCSCF orbitals and CASCI target states.
We therefore included the occupied $3p$ and unoccupied $3d$ orbitals
in the active space and optimized them using MCSCF with the plain QZ
basis, without added tight $d$ functions. Retaining only the inactive and active
orbitals reduced the maximum pointwise relative difference at $r=3$ bohr
from about $370\%$ with occupied HF orbitals to $90\%$ over (0--80) eV
in length gauge, relative to the respective centered calculations
[Fig.~\ref{fig:offcenter-atoms}(c)]. With the same MCSCF
model and the three added tight $d$ functions, the maximum difference
was about $12\%$. MCSCF optimization therefore gives a substantial
improvement when combined with tight $d$ functions, although it does not
fully recover the centered cross section.
Including all virtual orbitals as well reduces the maximum difference to
$0.2\%$, as in the HF model. The orbitals of the active space therefore
do not replace the virtual ones.

The local flexibility supplied by Gaussian virtual orbitals remains
effective as the atom is moved farther from the B-spline origin. For Ar
with the three added $d$ functions and all virtuals, the maximum
pointwise relative difference in length gauge from the corresponding
centered calculation remained about $0.2\%$ over (0--80) eV at
$r=3,5,8$ bohr, using $\ell_B=12,18,25$, respectively, with the $r=8$ bohr
result shown in Fig.~\ref{fig:offcenter-atoms}(d). The Gaussian orbitals follow the
nucleus and describe the local continuum, while the increasing
single-center cutoff accommodates the asymptotic partial waves required
by the larger spatial extent relative to the origin.

The velocity gauge gives the same picture. For Ar with all virtuals, the
corresponding maximum difference is about $0.2\%$ at the three
displacements. For Ne, Kr, and Xe at $r=3$ bohr, relative to the references
of Fig.~\ref{fig:offcenter-atoms}(a), it is $0.2\%$, $0.1\%$, and
$0.3\%$, respectively.
Sections~\ref{sec:h2plus-gauges} and~\ref{sec:gauge-consistency}
compare the two gauges in detail for H$_2^+$ and H$_2$.

We checked the B-spline angular convergence with all virtuals retained.
For Ar at $r=3$ bohr, increasing $\ell_B$ from 8 to 12 removed spurious
resonances near the upper end of the energy window, an artifact also
encountered in incomplete $R$-matrix
expansions~\cite{Tennyson2010RMatrix,Zatsarinny2006BSR}.
At $r=8$ bohr, increasing $\ell_B$ from 23 to 25 reduced the maximum pointwise
relative difference in length gauge from about $0.9\%$ to $0.1\%$.
At $r=5$, it decreased from $12\%$ at $\ell_B=12$ to $0.2\%$ at
$\ell_B=18$. The values $\ell_B=12$, 18, and 25 that give this accuracy
at $r=3$~bohr, 5~bohr, and 8~bohr exceed $kr$ at 80~eV, the top of the energy
window, by five to six units.
These results support choosing the Gaussian space to describe the local
atomic continuum and setting $\ell_B$ primarily by the electron energy
and target size.

\begin{figure}[tbp]
    \centering
    \includegraphics{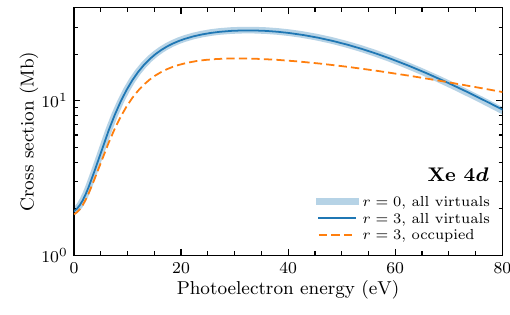}
    \caption{\label{fig:offcenter-xe4d}
    Xe $4d$ photoionization in length gauge with uncontracted cc-pwCVTZ-DK3.
    The displaced calculations at $r=3$ bohr use $\ell_B=14$ and retain
    occupied HF orbitals only (dashed) or all virtuals (solid). The broad
    translucent centered reference retains all virtuals and uses
    $\ell_B=4$.}
\end{figure}

Xe $4d$ ionization tests the same mechanism in a different outgoing
partial wave. Its dipole-accessible continua have $p$ and $f$ symmetry.
Like the missing occupied $d$ shell in Ar, the absence of occupied $f$
orbitals in Xe leaves the Gaussian space without the local flexibility
needed for the outgoing $f$ wave. We therefore
expect an analogous failure when virtual orbitals are excluded.
Using the five frozen-HF $4d^{-1}$ ionic components and $\ell_B=14$,
we found large displacement errors at $r=3$ bohr with occupied orbitals only
(Fig.~\ref{fig:offcenter-xe4d}). Retaining all virtuals of the
uncontracted cc-pwCVTZ-DK3 basis~\cite{Bross2014DKBasis}, obtained from the Basis Set
Exchange~\cite{Pritchard2019BSE}, supplies tight $f$ functions and
reproduces the centered length-gauge cross section to within about $2\%$
over (0--80) eV. Both Ar $3p$ and Xe $4d$ ionization thus
require local Gaussian flexibility in the angular symmetry of the
outgoing electron.

An advantage of \software{Prism} is that it treats virtual Gaussian
orbitals separately from the target orbitals: they augment only the
continuum space, limiting the additional two-electron integrals required
(Sec.~\ref{sec:integral-definitions}). For Ar at $r=3$ bohr with the QZ basis
plus three tight $d$ functions and $\ell_B=12$, adding 65 virtual orbitals
enlarged the Gaussian space from 9 to 74 orbitals with a modest increase
in integral calculation time from about 4 to 6 minutes on six threads.
Section~\ref{sec:technical-capabilities} gives further performance
comparisons, including the cost of increasing $\ell_B$.

Accurate integrals in these augmented bases require finer angular
quadrature for displaced atoms than for centered ones. In the rest of this section,
we examine this requirement using Ar with the QZ basis plus three tight $d$ functions
and all virtual orbitals. To test the central quadrature, we varied its
angular settings while keeping the atomic settings and $\ell_B$ fixed. At $r=3$ and $\ell_B=12$, the tested central settings with
$J=L_A\leq20$ produced spurious states below the physical neutral ground
state after Hamiltonian diagonalization. Increasing the settings to
$(23,23)$ or $(35,35)$ removed these states, and the two cross sections
agreed within $0.2\%$.

The central grid receives the complement of the atomic weight, with a
localized depletion around the displaced atomic sphere. Resolving this
transition requires finer angular quadrature as the sphere subtends a
smaller angle at the origin. Diffuse virtual orbitals extend through
this region, making their integrals sensitive to the central quadrature.

The required resolution also increases with $\ell_B$. For Ar at $r=5$ bohr
with an atomic-grid radius of 3.5 bohr, central settings $(35,35)$ were adequate at $\ell_B=12$ but produced
spurious states at $\ell_B=20$ with otherwise unchanged grid settings.
To account for both angular oscillations and the atomic sphere's angular
size, we explored the estimate
$J_{\mathrm c}\gtrsim\ell_B+C r/R_A^{\mathrm{grid}}$, where
$J_{\mathrm c}$ is the central Lebedev rule and $R_A^{\mathrm{grid}}$
is the atomic-grid radius. We used $C=13.3$, the value reported by
Liu et al.~\cite{Liu2025Overset} for their switching-function algorithm.
The estimate approximately describes the onset of stable calculations
at $r=3$ bohr and $5$ bohr, but underestimates the requirement at $r=8$ bohr, where
$(50,50)$ still produced spurious states and $(56,56)$ removed them at
$\ell_B=23$. The geometric dependence is useful guidance,
but the estimate is not a general convergence criterion: the Lebedev
rule number controls quadrature, whereas the overset estimate concerns
the wave-function cutoff. Unlike that overset construction~\cite{Liu2025Overset},
\software{Prism} permits overlapping atomic grids, giving greater
freedom in choosing their radii and integration weights.

For the atomic grids, we used $(J,L_A)=(20,20)$ through $\ell_B=18$
and $(26,26)$ at $r=8$ bohr for $\ell_B=23,25$
(Table~\ref{tab:offcenter-grids}). We selected these settings together
with the angular basis, without an independent scan of the atomic Lebedev rule.
Most central-grid tests also varied $J$ and $L_A$ together. At $r=5$ bohr
with an atomic-grid radius of 3.5 bohr, reducing only $L_A$ from 35 to 20
at fixed $J=35$ preserved stable eigenvalues but changed the cross
sections by up to $2\%$. These calculations at
large $\ell_B$ therefore require higher potential cutoffs as well as
finer Lebedev rules, whereas the pyrazine production grids allow
potential cutoffs well below the Lebedev rule numbers.

Spurious low-energy states from inadequate quadrature are distinct
from continuum-basis artifacts. At $r=8$ bohr, increasing $\ell_B$ from 23
to 25 at fixed grid settings removed spurious peaks in the cross sections at higher
photoelectron energies, whereas further refinement
 of the central grid at $\ell_B=23$ did not.

\subsection{\label{sec:h2plus-gauges}Photoionization of \texorpdfstring{H$_2^+$}{H2+} in length and velocity gauges}

\software{Prism} supplies the position and gradient matrices of
Eq.~\eqref{eq:transition-operators} that the latest version of
\software{Astra} uses to calculate photoionization in length and
velocity gauges. We first consider H$_2^+$. With a single
electron, there is no correlation, and the comparison between the gauges
tests the hybrid basis and the one-electron integrals alone.

In the electric-dipole approximation, the orientation-averaged cross
section for photon energy $\omega$ is~\cite{Lucchese1982N2}
\begin{equation}
 \sigma^{(g)}(\omega) = \frac{4\pi^2\alpha C^{(g)}} {3}
 \sum_{q,f}\,
 \Bigl|\,\bigl\langle\Psi_{fE}^{(-)}\big|\,
 \hat d_q^{\,(g)}\,\big|\Psi_0\bigr\rangle\,\Bigr|^2,
 \label{eq:photoionization-gauges}
\end{equation}
where $C^{(\mathrm L)}=\omega$ in length gauge and
$C^{(\mathrm V)}=1/\omega$ in velocity gauge. The corresponding dipole operators are
\begin{equation}
 \hat d_q^{\,(\mathrm L)} = \sum_j r_{jq},~~
 \hat d_q^{\,(\mathrm V)} = -\mathrm i
                         \sum_j \frac{\partial}{\partial r_{jq}}.
 \label{eq:photoionization-dipoles}
\end{equation}
In Eqs.~\eqref{eq:photoionization-gauges} and~\eqref{eq:photoionization-dipoles},
$q=x,y,z$ labels the Cartesian component, $j$ runs over the electrons,
and $\alpha$ is the fine-structure constant. The initial state $\Psi_0$ has energy $E_0$,
and $f$ labels the open ionization channels at $E=E_0+\omega$.
\software{Astra} computes the scattering states $\Psi_{fE}^{(-)}$ by
the pole-free Galerkin method with variational surface
matching~\cite{Marante2026SurfaceMatching}.

For exact eigenstates of the nonrelativistic electronic Hamiltonian
$\hat H$, the commutator $[\hat{\mathbf r},\hat H]=\mathrm i\hat{\mathbf p}$
gives identical cross sections in the two gauges~\cite{Grant1975Gauge}.
In a finite basis the two cross sections differ, and their difference
measures the quality of the bound and continuum states. The length form
weights the wave functions at large distances, and the velocity form
weights them closer to the nuclei, which lie 1~bohr from the B-spline
origin. The gauge agreement therefore tests both components of the
hybrid basis, the Gaussian orbitals near the nuclei and the B-splines in
the continuum, together with the mixed Gaussian--B-spline matrix
elements. At fixed nuclei, the Schr\"odinger equation for H$_2^+$
separates in prolate spheroidal coordinates, which provides an exact
reference. Reference~\cite{Marante2026SurfaceMatching} used it to test
the eigenphases of the continuum states obtained with \software{Astra}
and an earlier version of \software{Prism}.

We computed the photoionization cross section of H$_2^+$ from its
$1s\sigma_g$ ground state at the internuclear distance $R=1.99933$~bohr,
for electron energies up to 1.2~hartree. Light polarized along the
molecular axis leads to the $\sigma_u$ continuum, and light polarized
perpendicular to it leads to the $\pi_u$ continuum. The reference
calculation comprises four Gaussian orbitals, $1s\sigma_g$,
$2p\sigma_u$, and the two components of $2p\pi_u$, obtained by
state-averaged MCSCF in the aug-cc-pV5Z basis, and order-seven
B-splines with $\ell_B=8$ and a node spacing of $1/6$~bohr, which extend
to 20~bohr in \software{Prism} and to 100~bohr in \software{Astra}. It
is carried out in $D_{2h}$ symmetry, where the initial state is
${}^2A_g$ and the final states are ${}^2B_{1u}$ for parallel
polarization and ${}^2B_{2u}$ and ${}^2B_{3u}$ for perpendicular
polarization.

\begin{figure}[tbp]
    \centering
    \includegraphics{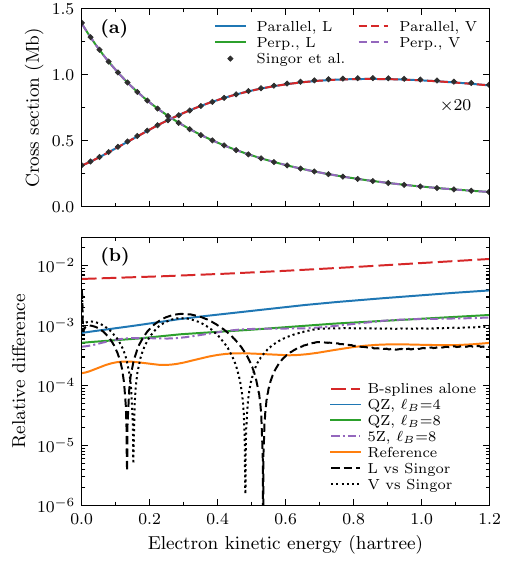}
    \caption{H$_2^+$ photoionization at fixed $R=1.99933$~bohr.
    (a) Parallel and perpendicular cross sections in length (L) and
    velocity (V) gauges for the reference calculation, the last
    row of Table~\ref{tab:h2plus-ladder}.
    Diamonds show the length-gauge theory of Singor et al.~\cite{Singor2023H2plus}
    at $R=2.0$~bohr and equal electron kinetic energy, with their
    parallel and summed transverse contributions to the orientation
    average multiplied by 3 and $3/2$, respectively.
    The parallel cross sections, both the present ones and
    those of Singor et al., are multiplied by 20 to highlight their
    agreement.
    (b) Orientation-averaged gauge difference
    $|\sigma^{(\mathrm V)}/\sigma^{(\mathrm L)}-1|$
    for the calculations of Table~\ref{tab:h2plus-ladder},
    where QZ and 5Z denote the aug-cc-pVQZ
    and aug-cc-pV5Z orbitals and ``Reference'' is the calculation of
    panel (a). ``L vs Singor'' and
    ``V vs Singor'' compare the reference cross sections
    with the published orientation average.}
    \label{fig:h2plus-gauges}
\end{figure}

Figure~\ref{fig:h2plus-gauges}(a) shows the parallel and
perpendicular cross sections. The two gauges coincide on the scale of
the plot for both polarizations and agree with the length-gauge results of Singor et
al.~\cite{Singor2023H2plus}. The orientation-averaged gauge difference,
$|\sigma^{(\mathrm V)}/\sigma^{(\mathrm L)}-1|$, is at most $0.052\%$
over the whole energy range [Fig.~\ref{fig:h2plus-gauges}(b)], and the
ground-state energy lies 0.14~meV above the exact value of
$-0.6026343844$~hartree. This agreement, at the level of five parts in
ten thousand, shows that the hybrid basis has the flexibility to
represent accurately both the bound and the continuum states of an
electron in the field of off-center nuclei. The orientation-averaged
cross sections differ from those of Singor et al.\ by at most $0.38\%$
in length gauge and $0.40\%$ in velocity gauge. Their calculation was
carried out at $R=2.0$~bohr, 0.00067~bohr from the present geometry.

\begin{table}[tbp]
    \caption{\label{tab:h2plus-ladder}
    Convergence of the H$_2^+$ calculation at $R=1.99933$~bohr. Each row
    changes one ingredient of the previous one. $\Delta E$ is the error
    in the ground-state energy. The gauge difference is the largest
    value of $|\sigma^{(\mathrm V)}/\sigma^{(\mathrm L)}-1|$ for the
    orientation-averaged cross section up to 1.2~hartree. The last row
    is the reference calculation of Fig.~\ref{fig:h2plus-gauges}(a),
    which also uses the finest quadrature, $(280,280,168)$.}
    \centering
    \small
    \begin{tabularx}{\columnwidth}{@{}l>{\raggedleft\arraybackslash}X>{\raggedleft\arraybackslash}X@{}}
        \toprule
        Calculation & \shortstack[r]{$\Delta E$\\(meV)} & \shortstack[r]{Gauge\\difference (\%)} \\
        \midrule
        B-splines alone\textsuperscript{a} & 180 & 1.3 \\
        Four aug-cc-pVQZ orbitals added & 1.3 & 0.39 \\
        $\ell_B=8$ & 1.3 & 0.15 \\
        aug-cc-pV5Z orbitals & 0.17 & 0.14 \\
        Spacing $1/6$~bohr & 0.14 & 0.052 \\
        \bottomrule
    \end{tabularx}

    \smallskip
    \raggedright
    \textsuperscript{a}Order seven, $\ell_B=4$, node spacing $1/3$~bohr.
\end{table}

Table~\ref{tab:h2plus-ladder} and
Fig.~\ref{fig:h2plus-gauges}(b) show how this accuracy is reached.
With B-splines alone at $\ell_B=4$, the energy is in error by 0.18~eV
and the gauge difference reaches $1.3\%$, because the origin-centered
functions must resolve the cusps at the two displaced nuclei through
their angular expansion (Sec.~\ref{sec:offcenter-atoms}). Four Gaussian
orbitals reduce the energy error to 1.3~meV and the gauge difference to
$0.39\%$, and they change the parallel cross section by up to $12\%$ in
length gauge and $9\%$ in velocity gauge. Increasing $\ell_B$ to 8
lowers the gauge difference to $0.15\%$, and replacing aug-cc-pVQZ with
aug-cc-pV5Z leaves it at $0.14\%$ while it lowers the energy
error from 1.3 to 0.17~meV. Halving the node spacing of the
B-splines lowers it to $0.052\%$. These calculations used
$(70,70,84)$ quadrature points, where the three numbers are the points
per region for the mixed one-electron integrals and the points per
interval for the nuclear-attraction and for the B-spline integrals.
Increasing them to $(140,140,84)$ and then to $(280,280,168)$ changes
the cross sections by less than $10^{-6}\%$. The one-electron integrals are
therefore converged, and the residual gauge difference is set by the
node spacing of the B-splines.

At $R=1.4$~bohr, we repeated the calculation with the Gaussian
basis, the fourteen molecular orbitals, the B-splines, and the grids of
the neutral H$_2$ calculation of Sec.~\ref{sec:gauge-consistency}. The
ground-state energy lies 0.28~meV above the exact value of
$-0.5699835281$~hartree, and the gauge difference is at most $0.14\%$
over the same range of electron energies.
This is the one-electron baseline for neutral H$_2$, examined next.

\subsection{\label{sec:gauge-consistency}Photoionization of \texorpdfstring{H$_2$}{H2} in length and velocity gauges}
In neutral H$_2$, the agreement between length and velocity gauges also
depends on how well the close-coupling expansion describes electron
correlation in the initial and final states~\cite{Gorczyca1997RMPS}.
We test this dependence by varying the number of ionic targets and
compare the cross sections obtained from Eq.~\eqref{eq:photoionization-gauges}
with independent calculations and experiment.
With the basis and grids of this section, the two gauges agree to
within $0.14\%$ in H$_2^+$ (Sec.~\ref{sec:h2plus-gauges}), which is the
one-electron baseline for the differences reported below.

\begin{figure}[tbp]
    \centering
    \includegraphics{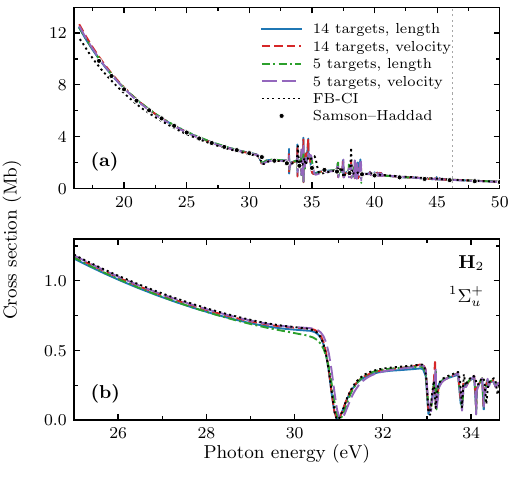}
    \caption{\label{fig:h2-photoionization}
    H$_2$ photoionization with fourteen
    or five ionic targets, in length and velocity gauges as labeled.
    Panel (a) shows the orientation-averaged total, and (b) the contribution
    from polarization along the molecular axis (one third of the parallel
    cross section).
    Black dotted curves are the free-boundary configuration-interaction (FB-CI)
    results of Volkmann et al.~\cite{Volkmann2026H2}, and points are the recommended
    photoabsorption cross sections of Samson and Haddad~\cite{Samson1994H2}.
    The theoretical first ionization thresholds are aligned to FB-CI
    in each panel. The vertical line in panel (a) marks the highest ionic
    threshold in the fourteen-target model.}
\end{figure}

\begin{figure}[tbp]
    \centering
    \includegraphics{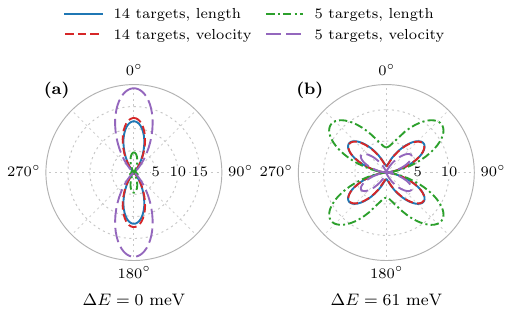}
    \caption{\label{fig:h2-mfpad-window}
    MFPADs for H$_2$, leaving H$_2^+$
    in its $X\,{}^2\Sigma_g^+$ ground state. Curves follow the model and
    gauge conventions of Fig.~\ref{fig:h2-photoionization}.
    The molecular axis and linear polarization lie along $z$, and angles in the
    $xz$ plane are measured from $+z$ toward $+x$.
    Energies are (a) at each model's sampled Q$_1$ window minimum and
    (b) $\Delta E=61$ meV above it. The minima occur at model photon energies
    30.809 and 30.826 eV for fourteen and five targets, respectively.
    Both gauges use the same energy within each model.
    Linear radii give $d\sigma/d\Omega$ in units of $10^{-3}$ Mb/sr,
    with a common scale for all four curves within each panel.}
\end{figure}

We considered the photoionization of H$_2$ in its $X\,{}^1\Sigma_g^+$ ground state
at a fixed internuclear distance of
1.4 bohr. 
The Gaussian basis was aug-cc-pV5Z~\cite{Dunning1989Basis,Kendall1992Augmented}
augmented on each H atom by one $s$, two $p$, two $d$, one $f$, and one $g$
diffuse shell, with the original diffuse $p$ exponent changed from
0.0744 to 0.09672. The resulting $[7s7p6d4f3g]$ basis contains
226 spherical Gaussian functions in total.
The fourteen H$_2^+$ target states correlate with the united-atom
(He$^+$) shells $n\leq3$, including both components of
degenerate levels. Their orbitals were obtained by state-averaged MCSCF
with one electron in fourteen active orbitals. These fourteen orbitals were retained
in the hybrid basis, without additional virtual orbitals. Order-seven B-splines with
node spacing 0.35 bohr extended to 50 bohr in \software{Prism} and
200 bohr in \software{Astra}, with $\ell_B=8$.
To test the effect of the close-coupling expansion, we also retained only
its five $n\leq2$ target components, using the same fourteen orbitals,
continuum basis, and integrals.

The central grid used $(J,L_A)=(23,20)$ and $h=0.05$ bohr,
while the H grids used $(35,32)$ and $h=0.015$ bohr.
Their radii of 0.8 bohr leave the B-spline origin mainly to the central
grid, following the approach discussed in Sec.~\ref{sec:pyrazine}.
The full basis exponents, contractions, and grid settings are supplied
in the accompanying input files.
The fast-path multipole cutoffs were 10, with moment Lebedev rule 26.
For the fourteen-target model, increasing $\ell_B$ from 6 to 8 together
with the atomic angular quadrature changed the sampled total cross section
by at most $0.04\%$ in length gauge and $0.03\%$ in velocity gauge.

With fourteen targets, our results in both gauges agree well with the free-boundary
configuration-interaction (FB-CI) calculations of Volkmann et al.~\cite{Volkmann2026H2}
and the experimental photoabsorption cross sections of Samson and
Haddad~\cite{Samson1994H2} as shown in Fig.~\ref{fig:h2-photoionization}.
In the smooth background region, (18--30) eV, the median relative
differences are $0.8\%$ between gauges and $0.8\%$ and $0.7\%$ from the
experimental values in length and velocity gauges, respectively.
Restricting the expansion to five targets changes this background little
but increases its median gauge difference to $1.5\%$.
The theoretical curves are compared after aligning their lowest ionic
thresholds, accounting for differences in the neutral-state energies.
The measured absorption includes nuclear motion, which is absent from
these fixed-nuclei calculations.

The parallel-polarization contribution in
Fig.~\ref{fig:h2-photoionization}(b) resolves the prominent
Q$_1$ $^1\Sigma_u^+$ autoionizing window
resonance~\cite{Sanchez1997Continuum,Sanchez1997DoublyExcited}.
Interference between direct ionization and excitation through the
resonance suppresses the cross section~\cite{Fano1961Resonances}, a feature reproduced by both
gauges and the independent FB-CI calculation~\cite{Volkmann2026H2}.

The molecular-frame photoelectron angular distributions (MFPADs) reveal
a stronger dependence on the close-coupling expansion near this resonance
(Fig.~\ref{fig:h2-mfpad-window}). Because the resonance positions differ
slightly, we compare each model at its own sampled window minimum and
61 meV above it. For ionization into the H$_2^+$ $X\,{}^2\Sigma_g^+$ channel,
both models show a change from predominantly axial emission to four
off-axis lobes. The fourteen-target results agree closely between gauges,
whereas the five-target model gives pronounced differences in the
strength and angular dependence of the emission. 

For the fourteen-target model, the gauge difference in the total cross
section grows above the highest retained ionic threshold near 46 eV. In calculations extending beyond the plotted
range, its median is about $6\%$ over (46.5--60) eV and
$15\%$ over (60--87) eV. The angular expansion controlled by $\ell_B$ is converged in this region.
The increasing gauge disagreement arises from the omission of higher
ionic channels from the close-coupling model.
As found in earlier studies~\cite{Gorczyca1997RMPS}, achieving gauge
agreement requires sufficiently extensive close-coupling expansions to
describe electron correlation accurately.

\subsection{\label{sec:h2-scattering}Electron scattering from \texorpdfstring{H$_2$}{H2}}
We have recently extended \software{Astra} to electron--molecule
scattering~\cite{Chattopadhyay2026ElectronScattering}. Here we compare
its electron-impact excitation cross sections for H$_2$, obtained using
\software{Prism} integrals, with the \software{UKRmol+} calculations of
Meltzer et al.~\cite{Meltzer2020MCCC}, which used \software{GBTOlib},
and the measurements of Zawadzki et al.~\cite{Zawadzki2018H2}.
This comparison complements the one for pyrazine in
Sec.~\ref{sec:pyrazine}. There, the same \software{Astra} calculation
was run with two integral libraries, which isolates the integrals. Here,
the two calculations share the physical model but no part of the
numerical implementation, since \software{UKRmol+} differs from
\software{Astra} in the integral library, in the scattering method, and
in the code. The comparison therefore tests the whole chain that starts
with the \software{Prism} integrals, with extensive close-coupling
models.

Both calculations used a fixed-nuclei approximation with an internuclear
distance of 1.448 bohr. In \software{Astra}~\cite{Chattopadhyay2026ElectronScattering},
the target states were
obtained by full configuration interaction in a triply augmented
cc-pVTZ basis~\cite{Dunning1989Basis,Kendall1992Augmented,Woon1994Response}
of 82 spatial orbitals. The close-coupling expansion
retained the 98 target states with vertical excitation energies below
30 eV.
Coupling to excited target states describes molecular polarization,
with closed channels contributing through virtual excitation.
The continuum basis used order-eight B-splines with $\ell_B=6$,
an inner radius of 90 bohr, and an outer radius of 150 bohr.
The \software{UKRmol+} calculation~\cite{Meltzer2020MCCC}
used the same target expansion and included configurations in which all
three electrons occupy target Gaussian orbitals.
\software{Astra} obtains the scattering solutions by variational surface
matching, whereas \software{UKRmol+} uses the R-matrix method.
Further details are given in
refs~\citenum{Chattopadhyay2026ElectronScattering,Meltzer2020MCCC}.

For \software{Prism}, the central and atomic grids had radii of 90 and
3 bohr and radial parameters $h=0.070$ and 0.015 bohr, respectively,
with $(J,L_A)=(14,14)$ on all grids. Both mixed one-electron quadrature
controls were 70. The fast-path multipole cutoffs were 10, with moment
Lebedev rule 26.
This calculation has the largest B-spline region in this work. The
diffuse functions of the triply augmented basis must be negligible at
its boundary (Sec.~\ref{sec:method-basis}), and the quadrature must
remain accurate over the whole region.
The most diffuse function of the basis, an $s$ Gaussian with
exponent 0.00153~bohr$^{-2}$, falls below $10^{-5}$ of its peak value
at 90~bohr.
With the current version of \software{Prism}, these integrals
take 39~minutes on eight threads of a second workstation, which has two
Intel Xeon Platinum 8362 processors, with a peak memory use of 289~GiB.

\begin{figure}[tbp]
    \centering
    \includegraphics{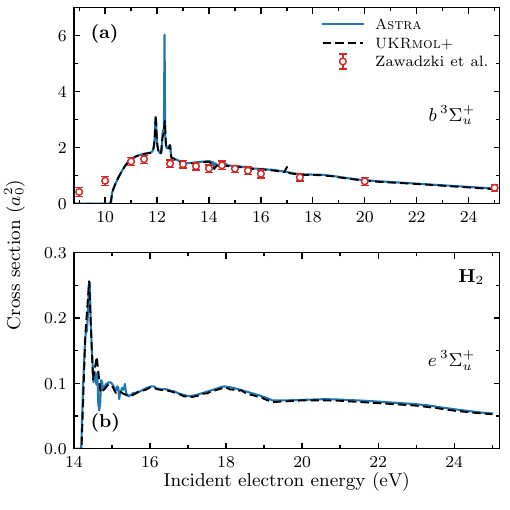}
    \caption{\label{fig:h2-scattering}
    Integral cross sections for electron-impact excitation of H$_2$ from
    the $X\,{}^1\Sigma_g^+$ ground state to excited states (a) $b\,{}^3\Sigma_u^+$ and
    (b) $e\,{}^3\Sigma_u^+$.
    Blue solid curves are the 98-target \software{Astra} results with
    $\ell_B=6$ (ref~\citenum{Chattopadhyay2026ElectronScattering}), and black dashed
    curves are the \software{UKRmol+} results~\cite{Meltzer2020MCCC}. 
    Red circles in panel (a)
    show the measurements of Zawadzki et al.~\cite{Zawadzki2018H2},
    with points and error bars digitized from their Fig.~4.}
\end{figure}

Both studies report inelastic cross sections for excitation from the
$X\,{}^1\Sigma_g^+$ ground state to several low-lying singlet and triplet
states. These include the dipole-allowed $B\,{}^1\Sigma_u^+$ and
$C\,{}^1\Pi_u$ channels, as well as singlet-to-triplet transitions.
Here we select two of the latter, the excitation to the lowest triplet,
$b\,{}^3\Sigma_u^+$, and to the higher $e\,{}^3\Sigma_u^+$ state, whose
orientation-averaged integral cross sections are shown in
Fig.~\ref{fig:h2-scattering}. A singlet-to-triplet transition cannot
proceed through the direct interaction. It takes place only through the
exchange of the incident electron with a target electron. Its cross
section is therefore governed by the exchange integrals
$(h_ig_a|h_jg_b)$ of Eq.~(\ref{eq:late-transform}), which draw on the
$(BG|BG)$ class, the most expensive of the four
(Sec.~\ref{sec:basis-cost}), evaluated with the multicenter Poisson
scheme and the separated moments of Sec.~\ref{sec:two-electron-method}.
The photoionization tests of the previous sections do not isolate these
integrals, because there the dipole matrix elements and the direct
interaction are always at work.

The two methods are in excellent agreement for both channels. For $b\,{}^3\Sigma_u^+$
 [Fig.~\ref{fig:h2-scattering}(a)],  they also
agree closely with the experimental background, with a difference
between the calculations of about $4\%$ at 25 eV. The prominent
resonances near 12 eV are absent from the measurements. As shown by
Meltzer et al.~\cite{Meltzer2020MCCC}, vibrational averaging smears out
these structures and smooths the excitation threshold, effects omitted
from both fixed-nuclei calculations shown here.
 For $e\,{}^3\Sigma_u^+$ [Fig.~\ref{fig:h2-scattering}(b)],
the agreement extends to the sharp near-threshold resonance and the
higher-energy background.
Since these transitions exist only through exchange, the agreement is a
direct end-to-end validation of the exchange integrals supplied by
\software{Prism}.

\subsection{\label{sec:mg-porphyrin}Photoionization of magnesium porphyrin}
The 37-atom magnesium porphyrin molecule
(C$_{20}$H$_{12}$MgN$_4$), shown in
Fig.~\ref{fig:molecular-structures}(b),
serves to demonstrate the generation of the integrals, and their
accuracy, for a large molecule within a multichannel photoionization
calculation. We focus on convergence with respect to the
\software{Prism} integration parameters, testing how the
grid-selection lessons from pyrazine carry over, and on the cost of the
integrals.
We do not attempt to converge the continuum and
many-electron spaces, including the asymptotic partial waves controlled
by $\ell_B$.
Converged photoionization spectra are left to a separate study, which
can build on earlier work on the electronic excitations of
Mg-porphyrin~\cite{Rubio1999MgPorphyrin,Seda2005Porphin} and on the
valence photoelectron spectra of Mg-porphyrin and related
porphyrins~\cite{Dolgounitcheva2005Porphyrin,Kitagawa1979Porphyrins,Novak2022Porphyrins}.

Our calculations used $D_{2h}$ symmetry, with Mg at the B-spline origin,
and HF orbitals from \software{Dalton} with the cc-pVTZ basis~\cite{Dunning1989Basis,Prascher2011Basis} of 922
Gaussian functions. Only the 86 occupied molecular orbitals were retained.
The close-coupling expansion included the eight lowest single-hole
doublet ions, constructed from these frozen HF orbitals, with
\software{Lucia} energies spanning 4.184 eV above the lowest threshold.
Radial B-splines of order seven used
45 equally spaced nodes from 0 bohr to 20 bohr, continued in \software{Astra}
to 150 bohr. We varied $\ell_B$ from 3 to 10 and considered
photoelectron energies up to 30 eV above the lowest ionic threshold.

Within the models used here, the cross sections are well
converged with respect to the tested integration parameters. We selected
the production grids by relaxing tight reference settings at $\ell_B=3$
while monitoring the cross sections. Table~\ref{tab:porphyrin-grids}
lists both sets. As for pyrazine, atomic angular settings
$(J,L_A)=(17,12)$ were sufficient, with radial parameters $h=0.02$ bohr
for the heavier atoms, 0.08 bohr for H, and 0.1 bohr for the central grid.

Porphyrin required larger atomic grids and finer central angular settings.
The atomic radii increase with distance from the origin, while Mg supplies
an atomic grid at the origin itself. At fixed production atomic settings,
increasing the central settings from $(47,24)$ to $(50,25)$ and
$(59,30)$ reduced the maximum pointwise difference in the length-gauge
cross section from the reference
above the highest threshold from about $1\%$ to $0.6\%$ and $0.3\%$.
Reducing the atomic radii instead introduced a narrow spurious peak
near 2.5 eV. 

\begin{table}[tbp]
    \caption{\label{tab:porphyrin-grids}
    Production and main $\ell_B=3$ reference grids for Mg-porphyrin.
    Atomic groups are identified by their distance $r_A$ from the origin.
    Distances, grid radii $R$ (\code{radius}), and radial parameters
    $h$ (\code{radial_spacing}) are in bohr. The last two columns give
    $(J,L_A)$, the \code{lebedev_rule} and \code{potential_lmax} in
    \code{grids.inp}. Radii and radial parameters are shared by both sets.}
    \centering
    \small
    \setlength{\tabcolsep}{3pt}
    \begin{tabularx}{\columnwidth}{@{}l*{4}{>{\centering\arraybackslash}X}@{}}
        \toprule
        Grid ($r_A$) & $R$ & $h$ & Production & Reference \\
        \midrule
        Central & 20 & 0.10 & $(59,30)$ & $(65,33)$ \\
        Mg (0) & 3.0 & 0.02 & $(17,12)$ & $(17,12)$ \\
        N (3.88) & 3.0 & 0.02 & $(17,12)$ & $(17,12)$ \\
        C (5.79) & 3.6 & 0.02 & $(17,12)$ & $(20,15)$ \\
        C (6.47) & 4.0 & 0.02 & $(17,12)$ & $(23,18)$ \\
        C (8.11) & 5.0 & 0.02 & $(17,12)$ & $(29,24)$ \\
        H (8.50) & 5.5 & 0.08 & $(17,12)$ & $(20,15)$ \\
        H (9.93) & 6.5 & 0.08 & $(17,12)$ & $(23,18)$ \\
        \bottomrule
    \end{tabularx}
\end{table}

At $\ell_B=3$, the production initial-state energy was 0.17 meV below
the reference. In the first 0.6 eV above the lowest threshold, the
relative area difference $D_W$ (Sec.~\ref{sec:pyrazine}) in the total
length-gauge cross section was $0.6\%$. Over (4.2--30) eV, above the
highest included threshold at 4.184 eV, the area difference
was $0.007\%$. Further refinement of the reference
itself, with finer radial and angular quadrature and larger atomic
grids, changed the initial-state energy by only 0.04 meV, the integrated
cross section in the first 0.6 eV by $0.12\%$ and above the highest threshold
by $0.005\%$.

We retained the production settings throughout $\ell_B=3,6,8,10$.
To check their accuracy at higher cutoff, we compared the $\ell_B=8$
calculation with a separate reference using central settings $(62,32)$
and atomic settings $(20,14)$. This reference also increased the
fast-path cutoffs from 20 to 21 and the moment rule from 53 to 56.
The production initial-state energy was 1.2 meV lower,
while the maximum pointwise and area differences in length gauge over
(4.2--30) eV were $0.07\%$ and $0.005\%$, respectively.

The fast path (Sec.~\ref{sec:two-electron-method} and Appendix~\ref{sec:inputs})
accounted for about $70\%$ of the primitive $(BG|BG)$ integrals at
$\ell_B=3$ and 8. These integrals bypass the multicenter
grids, so that the grid tests above do not cover them.
At $\ell_B=8$,
raising only the three fast-path cutoffs from 20 to 40 and the moment
rule from 53 to 65 changed the total
length-gauge cross section by at most $0.04\%$ over (4.2--30) eV.

At $\ell_B=3$, the integrated length-gauge cross sections from the
production and reference grids differed by $0.6\%$ in the first 0.6 eV
and by about $0.01\%$ above the highest threshold, where the pointwise
differences stayed within $0.3\%$. The dependence on the physical model
is much stronger. As we show next, increasing $\ell_B$ from 8 to 10
produces pointwise changes about two orders of magnitude larger in this
higher-energy window, and enlarging the ionic expansion improves gauge
agreement.

\begin{figure}[tbp]
    \centering
    \includegraphics{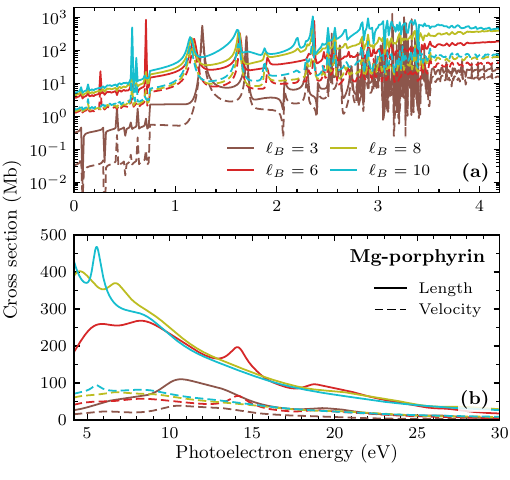}
    \caption{\label{fig:porphyrin-angular}
    Total photoionization cross sections of Mg-porphyrin at
    $\ell_B=3,6,8,10$ in length (solid) and velocity (dashed) gauges.
    All curves use the eight-ion model,
    the cc-pVTZ basis, and the production integration settings in
    Table~\ref{tab:porphyrin-grids}. Photoelectron energy is measured
    from the lowest ionic threshold. Panel (a) shows the region containing
    the ionic thresholds, and panel (b) shows the region above the highest
    included threshold.}
\end{figure}

Figure~\ref{fig:porphyrin-angular} compares the total cross sections in
length (solid lines) and velocity (dashed) gauges as $\ell_B$ increases.
All curves use the same production integration settings, whose selection
and convergence checks are discussed above. The sharp peaks near 14
and 19 eV at $\ell_B=6$ disappear at 8,
indicating spurious resonances from the restricted angular basis, as in
pyrazine. The changes between $\ell_B=8$ and 10 are smaller, but the
maximum pointwise relative differences above the highest threshold still
reach about $30\%$ in length gauge and $40\%$ in velocity gauge, using
$\ell_B=8$ as the reference. The molecular extent helps explain
the angular requirement: the outermost H atoms lie at $R=9.93$ bohr,
compared with 4.55 bohr for pyrazine. The semiclassical estimate
$\ell_B\simeq kR$ gives approximately 8.5, 12, and 15 at 10, 20, and
30 eV, so $\ell_B=10$ is unlikely to suffice over the entire energy range.
In the displaced-atom tests of Sec.~\ref{sec:offcenter-atoms}, the
converged $\ell_B$ exceeded $kr$ by five to six units, which would raise
these values to about 14, 18, and 20.

The length- and velocity-gauge cross sections in
Fig.~\ref{fig:porphyrin-angular} differ by a large factor, so these
spectra are not quantitative in either gauge. As discussed in
Sec.~\ref{sec:gauge-consistency}, gauge agreement depends on the
close-coupling description of the initial and ionized
states~\cite{Gorczyca1997RMPS}. It is generally hard to achieve for
large molecules, which have many ionic states, whereas our model includes
only the lowest eight single-hole states. Enlarging the ionic space from
the two lowest states, $1\,{}^2A_u$ and $1\,{}^2B_{2u}$, to eight
reduced the ratio of length- to velocity-gauge cross
sections integrated over the sampled (0--30) eV range from
roughly 7--8 to 4 at $\ell_B=6,8,10$.

The local continuum representation may also benefit from additional
Gaussian orbitals. The displaced-Ne example in
Sec.~\ref{sec:offcenter-atoms} showed visible differences from the
centered cross section even for a light atom when only occupied orbitals
were retained.
The C atoms in porphyrin lie as far as 8.1 bohr from the B-spline origin,
compared with 3 bohr in that Ne test. Since we retained only occupied
HF orbitals, adding virtual Gaussian orbitals is the next step
to test, complementing the increase in $\ell_B$ needed to represent
the asymptotic partial waves.

These calculations demonstrate integral evaluation for a 37-atom molecule
within a multichannel photoionization calculation. 
At this scale, the accuracy of the cross sections is limited by the
continuum basis and by the ionic model, and the integrals are converged
well beyond both. What limits the extension of the continuum is their
cost.
\software{Prism} integral generation took about 1 h 15 min at $\ell_B=3$
and about 41 h at $\ell_B=10$ on 30 threads of the same
workstation, with peak memory increasing from 30 to 349 GiB.
Section~\ref{sec:technical-capabilities} examines this growth in
computational cost in more detail.

\section{\label{sec:technical-capabilities}Computational performance and accessible calculation sizes}
This section explores how parallelism, molecular symmetry, basis choices,
and memory management determine the cost of the calculations discussed in
Sec.~\ref{sec:physics-tests}. The aim is to guide basis and resource choices for larger or more
accurate calculations. Timings cover the complete
\software{Prism} process, including initialization, integral evaluation,
transformation, and output, but exclude quantum chemistry and subsequent
\software{Astra} calculations.

Most calculations ran on our workstation, which has two Intel Xeon Gold
6548Y+ processors, each with 32 physical cores, and 1 TiB\footnote{One tebibyte (TiB) equals $2^{40}$ bytes.} of RAM.
Some calculations used nodes of the UCF Stokes cluster with two 24-core
Intel Xeon Gold 5418Y processors and 256 or 512 GiB of RAM.
Unless noted otherwise, we used one OpenMP thread per physical core,
Intel ifx release builds (2026.0.0 on our workstation and 2026.1 on Stokes),
and Intel MKL.

\subsection{\label{sec:parallel-scaling}Parallel scaling}
\begin{figure}[tbp]
    \centering
    \includegraphics{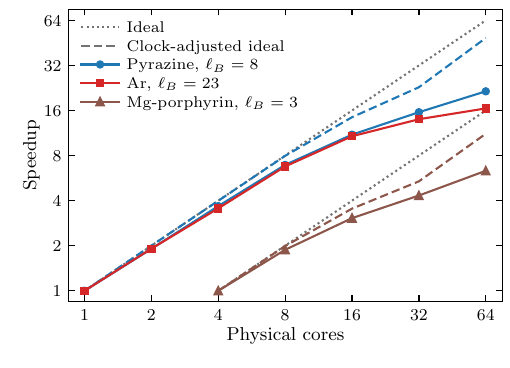}
    \caption{\label{fig:thread-scaling}
    OpenMP scaling of \software{Prism} measured on our workstation.
    Speedups are relative to one
    thread for pyrazine and argon and four threads for Mg-porphyrin.
    Dotted lines show linear scaling at constant clock frequency.
    Dashed lines account for the clock-frequency reduction and use the corresponding
    molecule's color. The argon estimates use the clock ratios measured
    for pyrazine.
    The steeper clock-adjusted slope between 32 and 64 threads reflects
    extending the run to a second CPU socket with an independent power budget.}
\end{figure}

\software{Prism} uses OpenMP~\cite{Dagum1998OpenMP} to parallelize integral
generation within a shared-memory node. We examine its scaling with the
number of threads for three cases from Sec.~\ref{sec:physics-tests}:
(i) pyrazine with the cc-pVQZ basis and $\ell_B=8$, (ii)
an argon atom displaced by $r=8$ with the cc-pVQZ basis plus three
tight $d$ functions, $\ell_B=23$, and with all virtual orbitals included, and (iii)
Mg-porphyrin with the cc-pVTZ basis and $\ell_B=3$. The integration grids used the production settings described in
Sec.~\ref{sec:physics-tests}.
Figure~\ref{fig:thread-scaling} and Table~\ref{tab:thread-scaling}
compare the speedups and runtimes on our workstation.

The processor clock rate decreases as more cores are loaded, falling from
about 4.0--4.1~GHz with up to eight threads to 2.7--2.9~GHz at 32 threads.
We therefore compare speedups with both constant-clock linear scaling
and estimates adjusted for this frequency reduction.

\begin{table}[tbp]
    \caption{\label{tab:thread-scaling}
    Runtime, speedup, and peak memory for Fig.~\ref{fig:thread-scaling}.
    Speedups are relative to one thread for pyrazine and argon and four
    threads for Mg-porphyrin. Parentheses give the clock-adjusted ideal speedups.
    The argon clock-adjusted ideals use the clock frequencies measured
    in the pyrazine sweep.
    }
    \centering
    \setlength{\tabcolsep}{3pt}
    \begin{tabularx}{\columnwidth}{@{}*{4}{>{\centering\arraybackslash}X}@{}}
        \toprule
        Threads & Time & Speedup & Memory \\
        & (h:min) & & (GiB) \\
        \midrule
        \multicolumn{4}{@{}l}{Pyrazine, $\ell_B=8$} \\
        1 & 1:54 & 1.0 (1.0) & 21.0 \\
        2 & 1:00 & 1.9 (2.0) & 21.1 \\
        4 & 0:31 & 3.7 (4.0) & 21.2 \\
        8 & 0:16 & 6.9 (8.0) & 21.4 \\
        16 & 0:10 & 11.0 (14.4) & 24.5 \\
        32 & 0:07 & 15.6 (22.9) & 26.4 \\
        64 & 0:05 & 21.5 (48.8) & 32.8 \\
        \midrule
        \multicolumn{4}{@{}l}{Ar, $r=8$, $\ell_B=23$} \\
        1 & 7:37 & 1.0 (1.0) & 473.1 \\
        2 & 3:59 & 1.9 (2.0) & 473.2 \\
        4 & 2:09 & 3.6 (4.0) & 473.4 \\
        8 & 1:07 & 6.8 (8.0) & 473.5 \\
        16 & 0:42 & 10.8 (14.4) & 473.6 \\
        32 & 0:33 & 14.0 (22.9) & 473.4 \\
        64 & 0:28 & 16.5 (48.8) & 475.1 \\
        \midrule
        \multicolumn{4}{@{}l}{Mg-porphyrin, $\ell_B=3$} \\
        4 & 5:25 & 1.0 (1.0) & 29.4 \\
        8 & 2:53 & 1.9 (2.0) & 29.5 \\
        16 & 1:46 & 3.1 (3.5) & 29.5 \\
        32 & 1:15 & 4.3 (5.4) & 29.7 \\
        64 & 0:51 & 6.3 (11.2) & 35.4 \\
        \bottomrule
    \end{tabularx}
\end{table}

\software{Prism} achieves nearly linear scaling through eight threads
and continues to accelerate all three calculations through 64 threads
(Fig.~\ref{fig:thread-scaling}). These substantial
overall gains are obtained despite the clock reduction and lower parallel
efficiency at high thread counts.

Memory grows much less rapidly than the thread count
(Table~\ref{tab:thread-scaling}). For example, increasing pyrazine from
one to 64 threads reduced runtime from nearly two hours to five minutes,
while peak memory increased from 21 to 33 GiB. Shared-memory parallelism
therefore accelerates the calculation without replicating its dominant
storage requirements on each thread. When RAM is the limiting resource,
the memory controls discussed in Sec.~\ref{sec:memory-tradeoff} provide a
complementary way to make the calculation accessible.

\subsection{\label{sec:symmetry-cost}Effect of molecular symmetry}
Exploiting molecular symmetry can substantially reduce both runtime
and memory. We repeated the pyrazine calculation with the cc-pVQZ basis and
$\ell_B=8$ in all supported subgroups of $D_{2h}$, preserving the same
29 Gaussian orbitals. Each run used 24 threads on a node of the UCF Stokes cluster.

Symmetry reduces both the number of nonzero integrals and the work needed
to evaluate each integral. For an Abelian group of order $g$, there are $g$ irreducible
representations. With approximately balanced orbital-pair populations,
only about $1/g$ of the two-electron integrals are symmetry allowed.
Symmetry-reduced integration provides another factor of $g$, giving an
ideal speedup of $g^2$ for the integration relative to $C_1$.
For $D_{2h}$, this corresponds to a factor of 64.

The measured timings follow this trend (Table~\ref{tab:pointgroup-cost}).
Using the full $D_{2h}$ symmetry reduced the runtime from 6 hours
8 minutes to 9 minutes, a factor of about 40, and peak memory from
82 to 27 GiB. Unequal symmetry-sector sizes and work outside the
symmetry-reduced integration prevent exact $g^2$ scaling. The large
savings nevertheless favor using the highest supported symmetry
compatible with the studied system.

\begin{table}[tbp]
    \caption{\label{tab:pointgroup-cost}
    Effect of point-group symmetry on pyrazine with the cc-pVQZ basis,
    $\ell_B=8$, and production grids, using 24 threads on Stokes.
    Speedups are relative to $C_1$. The ideal factor $g^2$ describes the symmetry-reduced work for balanced
    symmetry sectors, where $g$ is the group order.}
    \centering
    \setlength{\tabcolsep}{3pt}
    \begin{tabularx}{\columnwidth}{@{}*{5}{>{\centering\arraybackslash}X}@{}}
        \toprule
        Group & \shortstack{Time\\(h:min)} & \shortstack{Memory\\(GiB)} & Speedup & \shortstack{Ideal\\speedup} \\
        \midrule
        $D_{2h}$ & 0:09 & 26.7 & 40.2 & 64 \\
        $C_{2v}$ & 0:28 & 31.1 & 13.0 & 16 \\
        $C_{2h}$ & 0:24 & 43.2 & 15.4 & 16 \\
        $D_2$ & 0:23 & 43.4 & 15.8 & 16 \\
        $C_i$ & 1:31 & 51.7 & 4.0 & 4 \\
        $C_s$ & 1:31 & 52.0 & 4.1 & 4 \\
        $C_2$ & 1:30 & 51.8 & 4.1 & 4 \\
        $C_1$ & 6:08 & 82.3 & 1.0 & 1 \\
        \bottomrule
    \end{tabularx}
\end{table}

\subsection{\label{sec:basis-cost}Effect of basis size and retained orbitals}

\begin{table*}[tbp]
    \caption{\label{tab:basis-cost}
    Effect of the atomic basis and retained virtual orbitals on runtime
    and peak memory on our workstation. Times are in seconds.
    $GG^*$ combines the $(GG|GG)$, $(BG|GG)$, and $(BB|GG)$ stages.
    Parentheses give the ratio to the corresponding time in the first
    row of each block. Total time includes all \software{Prism} stages.
    These runs used earlier builds that lacked some memory optimizations,
    with the same build used within each pair.}
    \centering\footnotesize
    \begin{tabularx}{\textwidth}{@{}l*{5}{Y}@{}}
        \toprule
        Basis or retained space & \shortstack[l]{Atomic\\functions} & \shortstack[l]{Total time\\(s)} & \shortstack[l]{$GG^*$ time\\(s)} & \shortstack[l]{$(BG|BG)$ time\\(s)} & \shortstack[l]{Memory\\(GiB)} \\
        \midrule
        \multicolumn{6}{@{}l}{Pyrazine, $\ell_B=4$, 29 target orbitals, no virtuals, 64 threads} \\
        cc-pVTZ & 236 & 73.7 & 8.3 & 52.5 & 18.7 \\
        cc-pVQZ & 450 & 101.1 (1.4) & 32.5 (3.9) & 57.2 (1.1) & 19.2 \\
        \midrule
        \multicolumn{6}{@{}l}{Ar, $r=2$, $\ell_B=8$, 9 target and 9 virtual orbitals, 8 threads} \\
        cc-pVTZ & 34 & 51.5 & 1.5 & 24.2 & 10.8 \\
        cc-pwCVQZ & 109 & 103.3 (2.0) & 3.4 (2.3) & 33.9 (1.4) & 10.8 \\
        \midrule
        \multicolumn{6}{@{}l}{Ar, $r=3$, $\ell_B=12$, cc-pVQZ plus three tight $d$ functions, 9 target orbitals, 6 threads} \\
        Occupied only & 74 & 225.8 & 6.7 & 178.2 & 32.8 \\
        All 65 virtuals & 74 & 377.6 (1.7) & 58.1 (8.7) & 263.5 (1.5) & 48.7 \\
        \bottomrule
    \end{tabularx}
\end{table*}

Enlarging the atomic Gaussian basis, retaining more molecular orbitals,
and extending the B-spline basis affect the computational cost in
different ways. For a larger atomic basis at fixed integration grids
and number of retained orbitals, the atomic-pair potential evaluation
scales quadratically with the number of atomic Gaussian functions.
This work forms only part of the $(GG|GG)$, $(BG|GG)$, and $(BB|GG)$
stages. The $(BG|BG)$ stage works directly with Gaussian molecular orbitals
and is largely unaffected by the atomic basis size. Thus,
the total runtime grows much more slowly than quadratically with the number
of atomic Gaussian functions. This makes it practical to improve the
underlying quantum-chemistry basis without a comparable increase in
integral-generation cost.

For pyrazine, enlarging the atomic basis from 236 functions with cc-pVTZ
to 450 with cc-pVQZ increased total runtime by only about $40\%$, with
nearly unchanged peak memory (Table~\ref{tab:basis-cost}). The 29 Gaussian
orbitals and B-spline basis were unchanged. The combined
time for the three Gaussian-pair classes increased fourfold, but the
dominant $(BG|BG)$ time changed little.
Similarly, the Ar basis comparison increased the atomic basis by a
factor of 3.2 while only doubling the total runtime.

Within the retained Gaussian space, target orbitals and supplementary
virtual orbitals play different roles. The target space contains both
inactive and active orbitals of the quantum-chemistry model, whereas
the additional virtuals supplement the continuum basis. As discussed in
Sec.~\ref{sec:integral-definitions}, each required two-electron integral
has at least two target indices. Thus both Gaussian indices in
$(BG|BG)$ belong to the target space, and the number of these integrals
grows quadratically with the number of target orbitals at fixed B-spline
basis. Adding virtual orbitals leaves the primitive $(BG|BG)$ class
unchanged, but enlarges the $(GG|GG)$ and $(BG|GG)$ classes and the
final basis transformation.

The Ar comparison at $r=3$ and $\ell_B=12$ shows the practical benefit
of this distinction. Adding 65 virtual orbitals increased runtime from
about four to six minutes and peak memory from 33 to 49 GiB
(Table~\ref{tab:basis-cost}). The primitive $(BG|BG)$ count was unchanged,
although the stage time increased, partly through orbital tabulation
and preparation. At this modest cost, the virtual orbitals recovered the centered cross
section far more effectively than increasing $\ell_B$ with occupied
orbitals alone (Sec.~\ref{sec:offcenter-atoms}), making them an economical
way to improve the local continuum description.

At fixed radial discretization, the number of B-spline functions grows
as $(\ell_B+1)^2$, the number of spherical harmonics through
$\ell_B$. With the target Gaussian space fixed, the number of
$(BG|BG)$ integrals therefore grows nominally as $(\ell_B+1)^4$.
This rapid growth increases both computational work and storage.
It is not an exact runtime law, since symmetry, the fast path, and any
required quadrature refinement also affect the cost.

The angular-cutoff ladders in Table~\ref{tab:angular-cost} allow us to
estimate this scaling for each system. To compare runs with different
thread counts, we fit the accumulated CPU time, summed over threads,
to $(\ell_B+1)^p$. The fits give $p\approx2.8$ for pyrazine over
$\ell_B=4$--16 and $p\approx3.3$ for Mg-porphyrin over $\ell_B=3$--10.
The two Ar calculations at $\ell_B=12$ and 20 give $p\approx3.0$,
including the cost of tightening the central grid. Thus the measured
cost grows roughly cubically across these examples, more slowly than
the nominal fourth-power integral count. 

Peak memory grew more slowly than the nominal integral count, with
fitted powers between 1.8 and 2.5 across these systems. All runs in
Table~\ref{tab:angular-cost} used automatically selected memory settings,
without requesting a reduced memory budget. Nevertheless, the high-cutoff
calculations can require hundreds of GiB. Together with the runtime
growth, this reinforces the basis-selection lesson of
Sec.~\ref{sec:offcenter-atoms}: use Gaussian flexibility to describe the
continuum near the nuclei and choose $\ell_B$ primarily for the required
asymptotic partial waves. Memory management offers further savings
without changing that basis, as discussed next.

\begin{table}[tbp]
    \caption{\label{tab:angular-cost}
    Cost of increasing the B-spline angular cutoff $\ell_B$ on our workstation.
    Pyrazine and Mg-porphyrin use their production grids and the cc-pVQZ
    and cc-pVTZ bases, respectively. Ar retains occupied orbitals only,
    with cc-pVQZ plus three tight $d$ functions.}
    \centering
    \begin{tabularx}{\columnwidth}{@{}*{4}{>{\centering\arraybackslash}X}@{}}
        \toprule
        $\ell_B$ & Threads & \shortstack{Time\\(h:min)} & \shortstack{Memory\\(GiB)} \\
        \midrule
        \multicolumn{4}{@{}l}{Pyrazine} \\
        4 & 32 & 0:02 & 11.2 \\
        6 & 32 & 0:04 & 20.4 \\
        8 & 32 & 0:07 & 26.4 \\
        12 & 32 & 0:24 & 53.4 \\
        16 & 32 & 1:00 & 113.9 \\
        \midrule
        \multicolumn{4}{@{}l}{Ar, $r=3$} \\
        12 & 32 & 0:02 & 24.9 \\
        20 & 32 & 0:07 & 80.7 \\
        \midrule
        \multicolumn{4}{@{}l}{Mg-porphyrin} \\
        3 & 32 & 1:15 & 29.7 \\
        6 & 30 & 7:55 & 89.1 \\
        8 & 32 & 18:20 & 170.4 \\
        10 & 30 & 40:56 & 348.9 \\
        \bottomrule
    \end{tabularx}
\end{table}

\subsection{\label{sec:memory-tradeoff}Memory--runtime trade-offs}
The memory controls in Appendices~\ref{sec:inputs} and \ref{sec:running}
reduce workspace sizes and can move temporary data to disk, trading
runtime for lower RAM requirements without changing the physical model
or quadrature. These controls help larger calculations fit on a single
node, as required by the present shared-memory implementation.

The command-line option \code{-memory-target <target_memory>}
automatically adjusts workspace sizes and batching to meet a memory
budget while limiting the runtime cost. Without a numerical target,
it seeks faster settings without requesting a memory reduction,
providing the baseline in the first row of each block in
Table~\ref{tab:memory-target}. Specifying a target alone reduced peak
RAM by about $20$--$45\%$ at 1.3--2.5 times the baseline runtime.
Explicitly enabling temporary disk storage extended the reductions to
about $50$--$55\%$ at 2--4.5 times the same baseline runtime.
The useful trade-off depends on the calculation. For Ar,
a significant reduction from 473 to 306 GiB cost only about $35\%$ in
runtime, whereas reaching 226 GiB required 4.5 times the original
runtime. Pyrazine achieved a comparable fractional memory reduction at
twice the original runtime. These results favor choosing a target that
fits the available RAM, since pursuing the smallest attainable memory
requirement can be considerably more expensive.

Disk storage holds orbital-index tables and, optionally, integral values
outside RAM until they are needed. For these additional savings, enable
disk storage in \code{calculation.inp} and then request a lower
\code{-memory-target}.
Its benefit depends on how much data can be moved out of RAM, while the
additional reads and writes make runtime sensitive to the storage
system and its load. Our tests used a shared array of six hard disk
drives with ZFS RAIDZ2 (ref~\citenum{OpenZFSStoragePools}).
Table~\ref{tab:memory-target} reports the temporary disk
space separately from RAM.

We recommend combining \code{--dry-run} with \code{-memory-target}
to check a proposed memory target before launching a full calculation.
The estimate is generally conservative and agreed with measured
peaks to within about $10\%$ in most tests, although the Ar case with a
400 GiB target gave a $25\%$ overestimate. Some workspace sizes are
known only during the calculation, so a margin above the estimate
remains appropriate when allocating RAM.

\begin{table*}[tbp]
    \caption{\label{tab:memory-target}
    Peak RAM, runtime, and temporary disk use for different memory targets
    and storage settings, using 32 threads with the same model and quadrature within
    each block. A dash in the target column denotes
    \code{-memory-target} without a numerical target, requesting no
    memory reduction. Temporary files
    contain orbital indices alone or both indices and integral values.
    In the latter case, integral classes larger than 4 GiB use disk
    storage. Disk use is the largest total temporary-file size sampled
    at one-minute intervals, excluding final output.}
    \centering
    \begin{tabularx}{\textwidth}{@{}lX*{4}{>{\centering\arraybackslash}X}@{}}
        \toprule
        Target & Data on disk & Time & Estimated peak & Measured peak & Sampled disk \\
        (GiB) & & (h:min) & RAM (GiB) & RAM (GiB) & use (GiB) \\
        \midrule
        \multicolumn{6}{@{}l}{Pyrazine, $\ell_B=16$} \\
        --- & None & 1:02 & 116.2 & 114.0 & --- \\
        96 & None & 1:38 & 96.3 & 94.1 & --- \\
        81 & Indices & 1:46 & 81.2 & 80.5 & 86.1 \\
        55 & Indices and values & 2:03 & 54.8 & 51.8 & 201.2 \\
        \midrule
        \multicolumn{6}{@{}l}{Ar, $r=8$, $\ell_B=23$} \\
        --- & None & 0:33 & 496.1 & 473.4 & --- \\
        400 & None & 0:44 & 382.5 & 305.7 & --- \\
        330 & None & 0:48 & 323.9 & 282.1 & --- \\
        270 & None & 1:23 & 269.2 & 266.4 & --- \\
        256 & Indices and values & 2:01 & 254.1 & 245.0 & 235.2 \\
        247 & Indices and values & 2:03 & 244.3 & 235.1 & 260.2 \\
        228 & Indices and values & 2:27 & 227.8 & 225.5 & 278.4 \\
        \bottomrule
    \end{tabularx}
\end{table*}

\section{\label{sec:grid-selection}Practical guidance for grid selection}
The convergence and performance studies in Secs.~\ref{sec:physics-tests}
and \ref{sec:technical-capabilities} suggest practical starting choices
for the integration grids. Their parameters are coupled and are not
selected automatically by \software{Prism}, so these empirical
recommendations require convergence checks for each application.
We recommend monitoring observables at fixed physical model and basis:
uniformly tight integral tolerances can be costly without improving
the observables, since some integrals contribute negligibly to the
states of interest.

Before refining the grids, choose the continuum basis. Set $\ell_B$
primarily to resolve the asymptotic partial waves required by the
electron energy and molecular extent, and retain
Gaussian orbitals with suitable radial and angular flexibility to
describe the local continuum near the nuclei
(Sec.~\ref{sec:offcenter-atoms}).
For the radial B-spline basis, orders 7--9 work well, with a node
spacing $\Delta r$ inversely proportional to the highest electron
momentum of interest, $k_{\max}$. The inner-region node spacings used in
Sec.~\ref{sec:physics-tests} satisfied $\Delta r\,k_{\max}\leq1.4$ in
atomic units. For example, a spacing of 0.5~bohr at 80~eV gives
$\Delta r\,k_{\max}\simeq1.2$.
This node spacing is distinct from the integration-grid parameter
\code{radial_spacing}, which controls quadrature accuracy.
The B-spline radius \code{rmax} must satisfy the boundary-overlap check
(Appendix~\ref{sec:inputs}), so diffuse Gaussian orbitals require a larger
box and increase the cost.

We recommend a central grid and one atomic grid per atom, including
an atom at the origin (required with the default \code{standard_grid_layout=true}
in \code{grids.inp}).
When no atom lies at the origin, it is preferable to avoid
appreciable off-center atomic weight there, leaving the B-spline cusp to
be resolved on an origin-centered grid. This can be achieved by reducing
the atomic radii, or by adding an auxiliary grid at the origin, which
requires \code{standard_grid_layout=false} (Appendix~\ref{sec:inputs}). For
pyrazine, both gave accurate results, and the smaller radii were less
costly (Sec.~\ref{sec:pyrazine}).
The atomic grids resolve compact core orbitals,
allowing coarser radial quadrature on the central grid. In our tests,
\code{radial_spacing} of 0.08--0.1 bohr for H, 0.05 bohr
for He, 0.02 bohr for the tested heavier elements through Xe, and
0.1 bohr for the central grid were adequate. The default of 140 points
for both mixed one-electron controls (Table~\ref{tab:grid-input}) should
be sufficient for most applications.

Angular quadrature and potential cutoffs depend more strongly on the
retained orbitals, geometry, and atomic radii. Atomic settings $(J,L_A)=(17,12)$ provided
an economical starting point for pyrazine and Mg-porphyrin, despite
their different sizes. Porphyrin nevertheless required a finer central
grid. Increasing atomic radii can reduce the weight on the central
grid, but also increases the angular resolution required on the atomic
grids. Neither larger radii nor a finer central grid alone guarantee
improvement.

Grids selected at low $\ell_B$ often remain adequate over a range of
higher cutoffs, making these calculations useful for inexpensive initial
grid selection. Check them against tighter angular settings at the
largest intended $\ell_B$, particularly when it approaches or exceeds
the Lebedev rule numbers $J$ or potential cutoffs $L_A$.
A fixed margin between these parameters does not guarantee convergence:
pyrazine remained accurate at $\ell_B=16$ with atomic potential
cutoffs of 12, whereas displaced-atom calculations could fail even
with angular settings above $\ell_B$. The required resolution depends on
the geometry, partition weights, and retained orbitals, especially
when diffuse virtuals are included (Sec.~\ref{sec:offcenter-atoms}).

The fast-path controls require a separate convergence check because
these integrals bypass the multicenter grids (Sec.~\ref{sec:mg-porphyrin}).
Our tests support the default multipole cutoffs of 20 and moment
Lebedev rule 53 as practical starting values for this check.

Negative Coulomb-Gram eigenvalues (Appendix~\ref{sec:inputs}) were common
in our calculations. Values of order $-10^{-2}$ to
$-10^{-1}$ hartree were compatible with converged cross sections below
100 eV, and eliminating all of them could require unnecessarily tight
quadrature. Eigenvalues of order $-1$ hartree or more negative were
instead associated in some tests with spurious states below the physical
ground state of the $(N+1)$-electron system. Depending on the system,
the errors were controlled by the radial spacings, the angular rules,
the potential cutoffs, or the fast-path settings. These empirical scales
are not acceptance thresholds, and comparing observables with tighter
settings remains the decisive check. A warning should not be silenced
by increasing \code{r2_discard_threshold}, which removes the affected
functions and thus reduces the flexibility of the continuum basis
without improving the quadrature.

\section{\label{sec:conclusions}Conclusions and outlook}
\software{Prism} rests on five algorithmic choices. The Gaussian
functions enter the two-electron integrals as molecular orbitals from
the start, which for pyrazine replaces 236 atomic functions with 29
orbitals. The B-splines enter in primitive form, as in
\software{GBTOlib}, an established library for these integrals,
so that their compact support eliminates most of the B-spline pairs.
The integrals are evaluated by multicenter quadrature, which resolves
the compact orbitals of the off-center atoms. The orthogonalization
leaves most of the continuum functions as pure B-splines with definite
$\ell$ and $m$. The point-group symmetry reduces the integration
itself, by a factor of 40 for pyrazine in $D_{2h}$.

Taken together, these choices afford a remarkable boost in
execution speed and reduction in memory. In the most favorable case,
pyrazine in $D_{2h}$ symmetry, with identical basis sets and target
states and on the same workstation, the integrals required 74~seconds
and 19~GiB with \software{Prism}, against 7~hours 24~minutes and
692~GiB with \software{GBTOlib}~4. This is a factor of 360 in time and
of 36 in memory. The two sets of integrals give the same
photoionization cross sections, to within $1.5\%$ in the integrated
cross section near threshold and $0.06\%$ above the highest threshold.
A reduction of this size changes what can be computed. Mg-porphyrin, a
37-atom molecule with 922 Gaussian functions and 86 orbitals, comes
within reach of a single workstation.

The accuracy of the integrals rests on several independent tests, in
both length and velocity gauges.
For H$_2^+$, where electron correlation is absent, the two gauges
agree to about $0.05\%$, and refining the quadrature changes the cross
sections by less than $10^{-6}\%$.
For H$_2$, the cross sections agree
with independent photoionization and scattering calculations and with
experiment, and the two gauges agree to about $1\%$ at low photon
energies. For Ar displaced by up to 8~bohr from the B-spline origin, the
cross section of the centered atom is recovered to within $0.2\%$. For
Mg-porphyrin, the integrals are converged well beyond the accuracy of
the physical model, whose convergence in the continuum and ionic spaces
is left to a separate investigation. The grid refinements for pyrazine
and Mg-porphyrin also provide starting choices for other molecules.

The cost of \software{Prism} depends on the model in a way that favors
accurate calculations. Enlarging the atomic basis from triple to
quadruple zeta at fixed orbital space costs only $40\%$ more. Virtual
orbitals are also inexpensive, four to six minutes for 65 of them in Ar, and
they converge the continuum near a displaced nucleus far more
effectively than a larger $\ell_B$, whose cost grows roughly as its
third power. The practical rule is therefore to describe the continuum
near the nuclei with Gaussian functions and to choose $\ell_B$ for the
asymptotic partial waves alone. The full $D_{2h}$ symmetry reduces the
time by a factor of 40. The calculation scales with the number of OpenMP
threads, with a memory that grows much more slowly, and batching with
temporary disk storage halves the peak memory when needed, at the price
of a longer runtime.

For future releases, we plan to distribute both data and integral
evaluation across compute nodes using the Message Passing Interface
(MPI)~\cite{MPIForum2025,Gropp1996MPI}. This
would support models exceeding a single node's memory and provide
additional parallel speedup. We also aim to reduce runtime by a factor
of a few by offloading the dominant two-electron work to graphics
processing units (GPUs). Support for Gaussian
shells beyond $g$, partial integral runs, and recovery of interrupted
calculations would further broaden the basis choices and facilitate
long calculations.

Although we designed the integral output for \software{Astra}, external format
conversion can make the integrals available to other molecular
photoionization and scattering suites. The reduced integral cost supports
more accurate models for small and medium-sized molecules and systematic
extensions to larger targets. It also opens a path toward
strong-field calculations, which require larger continuum spaces, and
supports studies of nuclear motion, where the electronic calculation is
repeated at many geometries.

\renewcommand*\suppinfoname{Supporting Information}
\begin{suppinfo}
Numerical data underlying Figures 1--15 and the tables, input and output
files of the \software{Prism}, \software{Astra}, \software{Lucia}, and
\software{Dalton} calculations, and the scripts that redraw the figures,
with a README file describing the contents (ZIP)
\end{suppinfo}

\begin{acknowledgement}
We dedicate this work to the memory of Barry I. Schneider (1940--2024),
of the National Institute of Standards and Technology. Barry was a
coauthor of the multicenter quadrature scheme on which \software{Prism}
is built~\cite{Gharibnejad2021Quadrature}, and he was part of this
project from its beginning in 2016, when the transition-density-matrix
approach to molecular ionization in hybrid Gaussian--B-spline bases was
first laid out. In the years of meetings in Orlando and Gaithersburg
that followed, he brought to the project a vast repertoire of numerical
methods, the habit of challenging every assumption, and boundless
enthusiasm. Memories of Barry by his family and colleagues are collected
in ref~\citenum{Douguet2026Schneider}.

J. D. and L. A. were supported by the U.S. Department of Energy, Office of Science,
Office of Basic Energy Sciences under Award No.\ DE-SC0026377, ``Attosecond
Molecular Spectroscopy beyond the Fixed-Nuclei Approximation.''
C. M. acknowledges support by NSF MPS-Ascend Postdoctoral Research Fellowship under
Grant No.\ 2402225.
L. A., C. M., and S. C. also acknowledge support from the DOE CAREER Award No.\ DE-SC0020311.
S. C. and T. A. were supported by CHIPS Project 5.07: Coupling Computation and Machine Learning to Develop Novel Methods to Measure and Replace Environmentally Hazardous PFAS Chemicals.
J.D., C.M., and S.C. acknowledge support from OpenAI through the ChatGPT for
Academic Researchers program, which provided access to some of the AI tools used in
this work.

This research was supported in part through the computational resources and technical support provided by the Advanced Research Computing Center (ARCC) at the University of Central Florida (UCF), which is jointly supported by the UCF Office of the Provost, UCF Office of Research, UCF Institute for Simulation \& Training, Army Research Office (Award W911NF-18-1-0214), and National Science Foundation (Award 2346681).

Agentic AI tools from Anthropic (Opus 4.8, 5, and 5.5, Fable 5, 5.1, and 5.2)
and OpenAI (Sol 5.6, 6, and 6.1, Astra 6) were used to assist \software{Prism}
development and manuscript preparation. The authors supervised the use of
these tools, reviewed and edited the resulting material, and take full
responsibility for the content of the published article.
\end{acknowledgement}

\section*{Data and Software Availability}
The data underlying the figures and tables of this article, the input
files and compact outputs of the calculations, and the scripts that
redraw the figures are available in the Supporting Information.
\software{Prism} is available from the authors upon request. It is
free of charge for academic use, under a license agreement that requires
any work that uses the library to cite this article and
ref~\citenum{Gharibnejad2021Quadrature}.

\appendix

\section{\label{sec:codebase}Software design and calculation workflow}

\noindent\textbf{Program summary}

\smallskip
\noindent
\emph{Program Title:} \software{Prism}, version 1.0.0 \\
\emph{Distribution:} from the authors, upon request. \\
\emph{Licensing provisions:} license agreement, free of charge for
academic use, which requires citing this article and
ref~\citenum{Gharibnejad2021Quadrature} in any work that uses the library. \\
\emph{Programming language:} Fortran, C \\
\emph{Nature of problem:}
Photoionization and electron scattering calculations require one- and
two-electron integrals in a basis that describes both bound and continuum
electrons. Efficient evaluation of these integrals is essential for
accurate close-coupling models of molecules. \\
\emph{Solution method:}
Multicenter quadrature based on a modified Becke partition combines
atom-centered and extended central grids. Integrals are evaluated using
Gaussian molecular orbitals, B-splines, and spherical-harmonic expansions
of Coulomb potentials, then transformed to the final hybrid basis.
Batching and optional temporary disk storage control peak memory. \\
\emph{Additional comments including restrictions and unusual features:}
Molecular orbitals from quantum-chemistry software are supplied in a
Molden file. The supported point groups are $D_{2h}$ and its subgroups, Gaussian shells
are spherical through $g$, and the two-electron integrals cover a single continuum
electron. Effective core potentials are not supported. Parallel execution uses OpenMP on a single shared-memory
node. The integral output is designed for subsequent calculations of
observables with the separate many-electron program
\software{Astra}~\cite{Randazzo2023ASTRA,Marante2026SurfaceMatching,Chattopadhyay2026ElectronScattering}.
Other photoionization and scattering suites can use the integrals through
external conversion of the output to their input formats.

\medskip

Most of the \software{Prism} codebase is written in modern Fortran, with
small C components for logging, error termination, and operating-system access.
In this appendix,
we introduce the technical requirements and input files of \software{Prism},
explain how to run the program and its main computational
stages, and describe the integral output,
which is currently used by
\software{Astra} but which can be adapted to any other code based on
these hybrid functions.

\subsection{\label{sec:requirements} Technical requirements}

\software{Prism} is built using CMake 3.21 or later~\cite{CMakeDocumentation} and runs as a single
executable, \code{prism.x}.
The first release, described here, uses OpenMP~\cite{Dagum1998OpenMP} to distribute work
among threads on one shared-memory x86-64 node with Linux. 
Both Fortran and C compilers are required. We primarily used the Intel
2026 compilers (ifx~\cite{IntelFortran2026} and icx~\cite{IntelCCompiler2026}) and
GNU Fortran and GCC 13.3.0 (ref~\citenum{GCC133Manuals}).\footnote{Intel ifx 2023.0.0 has memory-corruption defects affecting
allocatable components of derived-type function results, which can produce
incorrect results or crashes even when the test suite passes. Versions
between 2023.0.0 and 2026.0.0 have not been tested.}

Linear algebra requires BLAS~\cite{Lawson1979BLAS,Dongarra1990BLAS3} and
LAPACK~\cite{Anderson1999LAPACK} with an eight-byte integer
interface (ILP64). Intel MKL~\cite{IntelMKL2026} is recommended but not required. A library with a
four-byte integer interface is incompatible and rejected by the CMake build.
File paths below are relative to the root of the \software{Prism} source distribution.
The \code{README.md} file gives a short example of building and running the program.
The build guide, \code{docs/BUILDING.md}, documents the build presets, installation
procedure, and tested combinations of compiler versions and libraries.
The distribution includes an automated CTest suite that checks
numerical kernels, physical invariants, and complete calculation workflows.

\subsection{\label{sec:inputs} Input specification}

\software{Prism} reads four required files from one input directory:
\code{molden.inp}, \code{symmetry_config.inp}, \code{bspline.inp}, and
\code{grids.inp}. The optional \code{calculation.inp} overrides run
controls. If it is omitted, the default values are used.
The names of these five files are fixed but the path to the input directory
is controlled by a command-line parameter (Appendix~\ref{sec:running}).

All input files, except for \code{molden.inp}, use key-value format with
one \code{key = value} assignment per line.
Blank lines and comments beginning with \texttt{\#} or \code{!}
are allowed. Keys are case-sensitive and unknown or repeated keys are
rejected. Logical values are written as \code{true} or \code{false}.
Below we summarize the required inputs and selected optional run controls.
The file \code{docs/CONTROL_KNOBS.md} gives their full definitions,
accepted values, and restrictions. The \code{examples/} directory
contains input files for selected calculations in Sec.~\ref{sec:physics-tests}.

\paragraph{Geometry and Gaussian orbitals}
The Molden file~\cite{Schaftenaar2000Molden,MoldenFormat}, \code{molden.inp},
exported by a quantum-chemistry program,
supplies the nuclear geometry, contracted Gaussian basis,
and molecular-orbital coefficients in its \code{[Atoms]}, \code{[GTO]},
and \code{[MO]} sections, all of which are required. Some exporters omit the \code{[Atoms]} section,
which must then be supplied before running \software{Prism}. The example
inputs distributed with the code illustrate the required file structure.
The \code{[Atoms]} header must specify \code{AU} for bohr or \code{Angs} for angstrom ($1\,\text{\AA}=10^{-10}\,\mathrm{m}$). The reader imports a single set of spatial molecular orbitals,
with \code{Spin=Alpha} or no spin label for each orbital. Records labeled
\code{Spin=Beta} are rejected, so files containing separate $\alpha$- and
$\beta$-orbital sets are not supported. The Gaussian basis may contain
spherical shells through $g$, but Cartesian $d$, $f$, and $g$ representations
are not accepted. Spherical shells must be declared with the corresponding
\code{[5D]}, \code{[7F]}, or \code{[9G]} tags, or their combined forms.
Each orbital must have a symmetry label consistent
with the symmetry input. Energy and occupation metadata, when present,
help diagnose the selection but do not determine which orbitals are used,
which is controlled by \code{symmetry_config.inp} discussed below.
\software{Prism} preserves the supplied orientation and origin of the molecule. In
particular, the molecular geometry must obey the declared point-group
operations exactly in the program's axis convention.

\paragraph{Symmetry and orbital selection}
The file \code{symmetry_config.inp} specifies the molecular symmetry
and Gaussian orbital selection. The required key \code{point_group}
accepts the case-insensitive values \code{c1}, \code{c2}, \code{ci},
\code{cs}, \code{c2v}, \code{c2h}, \code{d2}, and \code{d2h},
corresponding to $C_1$, $C_2$, $C_i$, $C_s$, $C_{2v}$, $C_{2h}$,
$D_2$, and $D_{2h}$ point groups supported by \software{Prism}, respectively.
For each irreducible representation (irrep), the required key \code{kept_mos} selects the first
specified number of orbitals, and the optional key \code{retained_virtuals} selects the
following Gaussian orbitals for the continuum space rather than the target
space, as defined in Sec.~\ref{sec:integral-definitions}.
If omitted, no virtual orbitals are included.
Both \code{kept_mos} and \code{retained_virtuals}
follow the order of orbitals given in the Molden file, not necessarily an energy ordering.
The orbitals of each representation must form one contiguous block.
Both counts can be specified either using case-insensitive irrep labels, for example for
\code{point_group = d2h},
\[
\begin{array}{@{}l@{}}
\mbox{\code{kept_mos          = B1u 1, Ag 2}}\\
\mbox{\code{retained_virtuals = Ag 1, B1u 2}}
\end{array}
\]
or numerically
\[
\begin{array}{@{}l@{}}
\mbox{\code{kept_mos          = 2 0 0 0 1 0 0 0}}\\
\mbox{\code{retained_virtuals = 1 0 0 0 2 0 0 0}}
\end{array}
\]
The labeled pairs may appear in any order, with each irrep named at most
once, and omitted entries default to zero.
The purely numerical form requires one nonnegative integer per irrep, including zeros,
in the fixed \software{Molpro} order~\cite{MolproSymmetryManual}. This ordering is listed in Table~\ref{tab:irrep-order}.
The labeled and numeric forms cannot be mixed within one assignment. 

\begin{table}[tbp]
\caption{Order of irreducible representations used by \software{Prism} for numeric orbital counts in
\code{symmetry_config.inp}.}
\label{tab:irrep-order}
\small
\begin{tabularx}{\columnwidth}{@{}l l l Y@{}}
\toprule
Point group & Irrep order & Point group & Irrep order \\
\midrule
$C_1$ & $A$ & $C_{2v}$ & $A_1, B_1, B_2, A_2$ \\
$C_2$ & $A, B$ & $C_{2h}$ & $A_g, A_u, B_u, B_g$ \\
$C_i$ & $A_g, A_u$ & $D_2$ & $A, B_3, B_2, B_1$ \\
$C_s$ & $A^{'}, A^{''}$ & & \\
\midrule
$D_{2h}$ & \multicolumn{3}{l@{}}{$A_g, B_{3u}, B_{2u}, B_{1g}, B_{1u}, B_{2g}, B_{3g}, A_u$} \\
\bottomrule
\end{tabularx}
\end{table}

\paragraph{B-spline basis}
The input file \code{bspline.inp} defines the B-spline basis that 
describes the continuum orbitals.
The polynomial degree of the B-spline functions
is one less than \code{order}, and the equidistant node spacing is given by
$\Delta r=(\mbox{\code{rmax}}-\mbox{\code{rmin}})/(\mbox{\code{num_nodes}}-1)$,
with the input keys listed in Table~\ref{tab:bspline-input}.
The radial box must be large enough that the retained Gaussian molecular
orbitals have negligible overlap with the B-spline functions at the matching
boundary $R_B$ (Sec.~\ref{sec:method-basis}). To check this, \software{Prism} sums the squared overlaps of the
normalized last inner B-spline functions with all retained molecular orbitals
across the angular channels and stops if this sum exceeds
\code{border_mo_overlap_ceiling} in \code{calculation.inp}
(default $10^{-6}$, see below).
The parameter \code{lmax} sets the B-spline angular cutoff $\ell_B$ and
thus the highest asymptotic partial wave of the continuum electron in
photoionization or electron scattering.

\begin{table}[tbp]
\caption{Keys of \code{bspline.inp}, which defines the B-spline basis.
\code{rmin} is optional, with its default shown. All other keys are
required, with illustrative values listed.}
\label{tab:bspline-input}
\small
\begin{tabularx}{\columnwidth}{@{}P{.22\columnwidth}P{.10\columnwidth}Y@{}}
\toprule
Option & Value & Note \\
\midrule
\code{order} & 8 & Order $k$ in Eq.~(\ref{eq:spline-basis}), from 1 to 128. Degree 7 in this example. \\
\code{num_nodes} & 41 & Number of nodes. Includes both radial endpoints. \\
\code{rmin} & 0 & Inner radius (bohr). Origin-centered basis. \\
\code{rmax} & 20 & Outer radius $R_B$ (bohr) in Eq.~(\ref{eq:spline-basis}). Must satisfy the boundary-overlap check. \\
\code{lmax} & 6 & B-spline cutoff $\ell_B$ in Eq.~(\ref{eq:spline-basis}), setting the asymptotic partial waves. \\
\bottomrule
\end{tabularx}
\end{table}

\paragraph{Integration grids}
The file \code{grids.inp} contains global settings followed by one
\code{[grid]} block per grid (Table~\ref{tab:grid-input}). The central
grid is centered at the coordinate origin, while atomic grids are
identified by the atom order in the Molden file. We recommend one central
grid and one atomic grid for every atom, including an atom at the origin.
Its atomic grid is distinct from the central grid. This layout is enforced
by the default \code{standard_grid_layout = true}.
The central grid carries the complementary
weight $w_0$ in Eq.~(\ref{eq:partition-weights}) and must cover the
B-spline radius and contain the atomic-grid spheres. The central-grid
radius can equal the B-spline box radius when all atomic-grid spheres
fit inside that box. Matching parameters on symmetry-equivalent atoms
allow their grid contributions to be shared, speeding up the calculation.
Otherwise, the program warns and evaluates the affected grids separately.

Additional grids can be placed at coordinates specified by
\code{center = x y z} in bohr, with \code{standard_grid_layout = false}.
In particular, an auxiliary grid at \code{center = 0 0 0} is distinct
from the central grid selected by \code{center = origin}. The auxiliary
grid has a damped weight like an atomic grid but adds neither a nucleus
nor Gaussian basis functions. Its use near the B-spline origin is illustrated in Sec.~\ref{sec:pyrazine}.

The grid radii set the integration extent and, for atomic grids, the
damping radius $R_A^{\mathrm{grid}}$ in Eq.~(\ref{eq:atomic-damping}).
The radial integration interval is divided into subintervals called
panels, with a separate Gauss--Legendre quadrature on each panel
(Sec.~\ref{sec:multicenter-quadrature}).
For a radial panel of width $d$, \code{radial_spacing} sets the
Gauss--Legendre point count to $\max(4,\lceil d/h\rceil)$, where $h$ is
the supplied spacing. It does not impose uniformly spaced radial points.
The option \code{lebedev_rule} selects the angular quadrature in
Eq.~(\ref{eq:multicenter-rule}). Its value is a rule number from 1 to 65,
not a number of points. The selected rule $J$ gives an angular quadrature
exact through spherical-harmonic degree $2J+1$.
The available values of $J$ (ref~\citenum{Lebedev1999Quadrature}) are
1--5, 7--11, 14, 15, and $17,20,23,\ldots,65$.
An unavailable rule is replaced by the next available rule.

The grid's \code{potential_lmax} sets $L_A$ in
Eq.~(\ref{eq:local-potential}), the multipole cutoff for the $(BG|BG)$ potential,
which by default cannot exceed the selected Lebedev rule number.
The global point counts control the mixed one-electron quadratures and
the radial B-spline integrals (Sec.~\ref{sec:one-electron-method}).
The Lebedev rule $J$ and potential cutoff $L_A$ control angular
integration accuracy, independently of the asymptotic partial-wave
cutoff $\ell_B$. The integration parameters require convergence checks
at fixed orbital basis. Section~\ref{sec:physics-tests} examines their
effect on observables, and Sec.~\ref{sec:grid-selection} gives practical
starting choices based on those tests.

\begin{table}[tbp]
\caption{Input in \code{grids.inp}. Global settings are optional, with the
defaults listed below. All five keys in each \code{[grid]} block are required.
Global keys precede the repeated \code{[grid]} blocks. The per-grid
values illustrate an atomic grid. Example values do not establish
convergence for an arbitrary molecule.}
\label{tab:grid-input}
\small
\begin{tabularx}{\columnwidth}{@{}P{.32\columnwidth}P{.10\columnwidth}Y@{}}
\toprule
Option & Value & Note \\
\midrule
\multicolumn{3}{@{}l}{Global settings} \\
\code{standard_grid_layout} & \code{true} & Require one central grid and one atomic grid per atom. \\
\code{one_el_points_per_region} & 140 & Radial points per region for mixed one-electron integrals, e.g., Eq.~(\ref{eq:mixed-overlap}). \\
\code{nuclear_u_points_per_interval} & 140 & Points per $u$ interval after transforming Eq.~(\ref{eq:laplace-gaussian}). \\
\code{bspline_points_per_interval} & 84 & Gauss--Legendre points per B-spline knot interval. \\
\midrule
\multicolumn{3}{@{}l}{Each \code{[grid]} block} \\
\code{center} & 1 & Atom index in Molden order, starting at 1. Use \code{origin} for the central grid, or \code{x y z} (bohr) for a custom grid. \\
\code{radius} & 3 & Grid radius (bohr). Atomic damping radius in Eq.~(\ref{eq:atomic-damping}). \\
\code{radial_spacing} & 0.1 & Radial resolution parameter $h$ (bohr). Sets the Gauss point count per panel. \\
\code{lebedev_rule} & 14 & Lebedev rule $J$ for Eq.~(\ref{eq:multicenter-rule}). \\
\code{potential_lmax} & 14 & Potential cutoff $L_A$ in Eq.~(\ref{eq:local-potential}). \\
\bottomrule
\end{tabularx}
\end{table}

\begin{table*}[tbp]
\caption{Selected optional controls in \code{calculation.inp}.
The Value column lists defaults, which apply when a key is omitted. Omitted directory keys disable
the corresponding temporary disk storage. The literal value
\code{unbounded} keeps the whole integral class in RAM.
Byte budgets accept integer byte counts with optional \code{K}, \code{M},
\code{G}, or \code{T} suffixes for $2^{10}$, $2^{20}$, $2^{30}$, or
$2^{40}$ bytes, respectively.
}
\label{tab:calculation-input}
\small
\begin{tabularx}{\textwidth}{@{}P{.31\textwidth}P{.12\textwidth}Y@{}}
\toprule
Option & Value & Note \\
\midrule
\code{multipole_lmax} & Basis-dependent & Highest order $L$ in Eq.~(\ref{eq:transition-operators}). Default $\min[\max(6,2\ell_B),85]$, with $\ell_B$ set by B-spline \code{lmax}. \\
\code{one_electron_threshold} & $10^{-11}$ & Final one-electron integral screen. Does not control quadrature accuracy. \\
\code{two_electron_threshold} & $10^{-11}$ & Final two-electron integral screen. Does not control quadrature accuracy. \\
\code{gggg_source} & \code{grid} & Source of the all-Gaussian class. \code{import} requires compatible \software{Dalton} integral files. \\
\code{fp_lmax_touch} & 20 & Disjoint-support multipole cutoff for touching radial supports. Sets the maximum moment order. \\
\code{fp_lmax_near} & 20 & Cutoff for supports separated by one knot interval. Cannot exceed \code{fp_lmax_touch}. \\
\code{fp_lmax_far} & 20 & Cutoff for supports separated by at least two knot intervals. Cannot exceed \code{fp_lmax_touch}. \\
\code{fp_leb_rule} & 53 & Lebedev rule for the disjoint-support moments, independent of the atomic-grid rules. \\
\code{r2_discard_threshold} & $10^{-6}$ & Discard cutoff for the second projected complement. Increasing this threshold removes more nearly dependent B-spline-derived directions. \\
\code{gram_schmidt_norm_floor} & $10^{-7}$ & Minimum squared norm after projection. Lowering this threshold admits more nearly dependent columns. \\
\code{border_mo_overlap_ceiling} & $10^{-6}$ & Overlap limit for retained molecular orbitals at the matching boundary. First check whether \code{rmax} is large enough. \\
\code{two_el_row_spill_dir} & Omitted & Store tables of orbital indices identifying the integrals on disk to lower peak RAM. Absolute directory path. \\
\code{two_el_store_class_max_bytes} & \code{unbounded} & Largest complete integral class to keep in RAM. A finite value requires \code{two_el_store_spill_dir}. \\
\code{two_el_store_spill_dir} & Omitted & Store temporary integral values on disk to lower peak RAM. Absolute directory path. Set together with a finite \code{two_el_store_class_max_bytes}. \\
\bottomrule
\end{tabularx}
\end{table*}

\paragraph{Calculation controls}
The optional file \code{calculation.inp} sets numerical tolerances,
multipole cutoffs, and memory controls.
Most settings do not need adjustment in routine calculations and the subset of options
most relevant for users is listed in Table~\ref{tab:calculation-input} and discussed below.

The options \code{one_electron_threshold} and
\code{two_electron_threshold} specify the magnitude below which final
integral values are discarded, that is, not saved in the output files.
They do not control quadrature accuracy,
but their effect on subsequent calculations should be checked.
The option \code{multipole_lmax} sets the highest electric multipole
rank $L$ in Eq.~(\ref{eq:transition-operators}). Its default is
$\min[\max(6,2\ell_B),85]$. It selects the electric multipole operators
to be calculated, independently of the cutoffs used to evaluate the
Coulomb integrals.

For the disjoint-support $(BG|BG)$ integrals of the fast path
(Sec.~\ref{sec:two-electron-method}), \code{fp_lmax_touch},
\code{fp_lmax_near}, and \code{fp_lmax_far} set $L_f$ in
Eq.~(\ref{eq:separated-moments}) according to the separation of the radial
supports. The option \code{fp_leb_rule} selects the angular quadrature
for these moments.
These moment cutoffs and their angular quadrature require separate
convergence checks, since refining the multicenter grids does not
refine integrals evaluated by this route.

Nearly dependent hybrid functions require particular care. The option
\code{r2_discard_threshold} removes B-spline combinations whose component
orthogonal to the Gaussian space has squared norm $1-\lambda$ below the
threshold. Here $\lambda$ is the squared Gaussian-space projection
from the second decomposition in Sec.~\ref{sec:method-basis}.
Normalizing a small remaining component produces large expansion
coefficients, which can amplify
numerical errors in the final integral transformation. Raising this
threshold reduces this amplification by removing more functions, but also
reduces the flexibility of the continuum basis and can impair its accuracy.
The discard threshold should not be increased solely to suppress an
amplification warning, since this changes the continuum basis without
improving the underlying integrals.
The related \code{gram_schmidt_norm_floor} sets the minimum squared norm
after Gram--Schmidt projection. Lowering it admits more nearly dependent
functions. Orthogonality and reconstruction ceilings instead set
acceptance limits, and relaxing them does not improve numerical accuracy.

\software{Prism} warns when the amplification factors are large.
For each selected final orbital $h$,
it also tests the Coulomb-Gram matrix $(g_a h|g_b h)$ of the pair densities
$g_a h$, with $g_a$ and $g_b$ Gaussian orbitals of the same irreducible
representation. This matrix must be positive semidefinite, so a negative
eigenvalue beyond numerical tolerance signals an error in the integrals.
These errors can have little effect on observables when the affected
functions describe high-energy modes with little contribution in the
energy range of interest. Nevertheless, observable convergence must be
checked against finer quadratures and any change to the basis-discard
threshold. These diagnostics issue warnings without altering the calculation.
Section~\ref{sec:grid-selection} discusses their interpretation and the
effect of amplified errors and negative eigenvalues on observables.

The option \code{border_mo_overlap_ceiling} limits the retained-orbital
overlap at the matching boundary, providing a check on the B-spline box
size. If the Gaussian orbitals extend to this boundary, increase
\code{rmax} in \code{bspline.inp}.

By default, \code{gggg_source = grid} evaluates the $(GG|GG)$ integrals
numerically on the integration grids. They can optionally be imported
from \software{Dalton}~\cite{Aidas2014Dalton} with \code{gggg_source = import}.
The code documentation gives details of the import requirements and
all calculation controls.

To reduce random-access memory (RAM) use, \software{Prism} can write temporary data to disk
and read them back when needed. This temporary disk storage, called
spilling in the key names, can
be applied separately to the tables of orbital indices that identify
the integrals and to the integral values being assembled for output.
For the latter, \code{two_el_store_class_max_bytes} sets the largest
complete integral class to keep in RAM. Larger classes are assembled
in smaller blocks using temporary files. Table~\ref{tab:calculation-input}
lists the controls and the directories for these files. Both forms of
temporary disk storage are disabled by default and require explicitly supplied
absolute directory paths. 

\subsection{\label{sec:running} Running the program}

\begin{table}[tbp]
\caption{User-relevant command-line options for \code{prism.x}. The listed directory names are defaults. A dash denotes an option
that takes no value.}
\label{tab:cli}
\small
\begin{tabularx}{\columnwidth}{@{}P{.28\columnwidth}P{.15\columnwidth}Y@{}}
\toprule
Option & Value & Note \\
\midrule
\code{-indir} & \code{input} & Input directory. \\
\code{-outdir} & \code{output} & Output directory. \\
\code{--dry-run} & --- & Check input and report resource estimates. No integral output. \\
\code{-memory-target} & GiB or no value & Adjust memory settings. No value uses the original estimated peak as the ceiling. \\
\code{--overwrite} & --- & Permit replacement of an existing result or run log. \\
\code{--help} & --- & Print usage and exit. Used alone. \\
\code{--version} & --- & Print build provenance and exit. Used alone. \\
\bottomrule
\end{tabularx}
\end{table}

A \software{Prism} calculation is launched from the shell as
\begin{lstlisting}[style=prismcode]
prism.x -indir input -outdir results
\end{lstlisting}
where \code{input} is a directory containing the input files and \code{results}
is the output directory created at runtime.
Table~\ref{tab:cli} lists the command-line options relevant to users.
Standard output and error diagnostics are also saved automatically in
\code{prism.log} in the output directory.\footnote{The C logging shim
uses a separate process to copy standard output and error to their original
streams and the log file. Thus \code{top} can show two \code{prism.x}
processes even for a single-thread calculation. Only one performs the
calculation.} If input validation or run
preparation fails before that directory is created, the log is saved as
\code{prism_refused.log} in the working directory. An output directory
containing an earlier result or \code{prism.log} is protected from reuse
unless \code{--overwrite} is supplied.

By default, \software{Prism} runs on one thread. For a multithreaded
calculation, set the \code{OMP_NUM_THREADS} environment variable and, when using MKL,
\code{MKL_NUM_THREADS} before launching the program, for example:
\begin{lstlisting}[style=prismcode]
export OMP_NUM_THREADS=8
export MKL_NUM_THREADS=8
\end{lstlisting}
If \code{MKL_NUM_THREADS} is unset, MKL follows the OpenMP setting.
Within OpenMP parallel regions, \software{Prism} restricts MKL calls to
one thread to avoid nested oversubscription.

We recommend a dry run before each full calculation:
\begin{lstlisting}[style=prismcode]
prism.x -indir input -outdir results --dry-run
\end{lstlisting}
The dry run checks the inputs and estimates peak memory and disk use without
evaluating the integrals, allocating large work arrays, or writing
integral output. Its log is saved as \code{prism_dryrun.log} in the working
directory and replaced by the next dry run there.
Use the intended thread count for the memory estimate, since some
workspaces depend on it. Numerical basis checks and integral diagnostics
require the full calculation, and the estimated peak is not a hard bound
on process memory.

The file \code{calculation.inp} provides options for workspace sizes and
integral-transformation batches, described in the code documentation.
The command-line option \code{-memory-target} automatically adjusts these
settings to bring estimated peak RAM within a requested budget while
limiting the runtime cost, overriding the corresponding input values.
Its value is a positive number of GiB, without a unit suffix.
For example, a target of 250 GiB is requested with
\begin{lstlisting}[style=prismcode]
prism.x -indir input -outdir results \
    -memory-target 250
\end{lstlisting}
After reducing memory use as needed, the program seeks faster settings
within the lower of the target and the original estimated peak.
With no value, \code{-memory-target} seeks faster settings without
increasing that original estimate. If a supplied target cannot be met,
a full run stops with status 79, while a dry run reports the unmet target.
Temporary disk storage can make lower RAM targets attainable, but must be enabled
separately using the controls in Table~\ref{tab:calculation-input}.
Section~\ref{sec:memory-tradeoff} compares the memory savings and runtime
costs of these options.

\begin{table}[tbp]
\caption{Exit statuses returned by \software{Prism}. A process terminated
externally, for example by the operating system or a batch scheduler,
may instead have a system-dependent status.}
\label{tab:exit-status}
\small
\begin{tabularx}{\columnwidth}{@{}rY@{}}
\toprule
Status & Meaning \\
\midrule
0 & Successful run, successful dry run, help, or version request. \\
64 & Invalid command-line usage. \\
65 & Refused input: invalid value, file contents, or option combination. \\
70 & Internal error indicating a possible software defect. Report to the developers. \\
71 & Resource failure, such as an unsuccessful allocation. \\
74 & Input/output failure, such as an unreadable input or failed write. \\
79 & Unmet numerical acceptance criterion or configured resource limit. \\
\bottomrule
\end{tabularx}
\end{table}

The program reports invalid input before beginning the integral
calculation. Its effective settings and their origin (input, default, or memory target)
are recorded in the log, together with orbital selections and numerical
diagnostics. Table~\ref{tab:exit-status} distinguishes input and resource
problems from internal failures and unmet numerical acceptance criteria.
The error codes follow the BSD \code{sysexits.h}
convention~\cite{FreeBSDSysexits}, except for
79, which is specific to \software{Prism} and indicates an unmet numerical
acceptance criterion or resource limit, including the memory target.
The reported quantity and the relevant control should be examined before
rerunning.

After input validation, \software{Prism} constructs the integration grids
and hybrid basis, then evaluates, transforms, and writes the one-electron
integrals. The two-electron classes of Eq.~(\ref{eq:integral-classes}) are
then evaluated in the intermediate basis. Their final hybrid
transformation writes results directly to the output files, avoiding a
complete array of transformed two-electron integrals. Batched
transformation and disk storage of the orbital-index tables are off by
default. With both enabled, the three classes containing
a Gaussian pair are evaluated first, followed by evaluation and
transformation of $(BG|BG)$ contributions in batches to reduce memory use.

\subsection{\label{sec:outputs}Output files}

\software{Prism} writes binary integral files in the requested output
directory. They contain the final
hybrid-basis integrals defined in Sec.~\ref{sec:integral-definitions},
grouped by operator and symmetry. The files \mbox{\code{Overlap},}
\mbox{\code{Kinetic},} and \code{NuclAtt} contain the overlap, kinetic-energy,
and nuclear-attraction matrices, respectively. The file \code{Hamilto}
contains the one-electron Hamiltonian matrix, formed by adding the
kinetic-energy and nuclear-attraction matrices. The files \mbox{\code{Coord_X},}
\mbox{\code{Coord_Y},} and \code{Coord_Z} contain the Cartesian position matrices,
while \mbox{\code{Nabla_X},} \mbox{\code{Nabla_Y},} and \code{Nabla_Z} contain the
Cartesian gradient matrices. As in Eq.~(\ref{eq:transition-operators}),
the latter give momentum matrices after multiplication by $-\mathrm i$.
The file \code{locorbs_moments} contains transition multipoles between
target Gaussian orbitals up to \code{multipole_lmax}. The two-electron
Coulomb integrals are stored in \mbox{\code{biel},} with the target-space
restriction described in Sec.~\ref{sec:integral-definitions}.

The file \code{prism_astra_manifest.dat} records the orbital ordering,
symmetry labels, basis descriptors, screening thresholds, input-file
hashes, and build provenance, together with an inventory of the output
files. Hybrid expansion coefficients are stored separately in
\code{coefficients.bin}.
The manifest is written last, so that its presence marks a complete
output set.

The text files \code{grids.out} and \code{orthogonalization_report.out}
describe the integration grids and hybrid-basis construction,
respectively. The boundary-overlap diagnostic is saved in
\mbox{\code{prism_border_mo_overlap.json},} while
\code{hybrid_numerical_checks.json} records the amplification factors
and Coulomb-Gram checks discussed in Appendix~\ref{sec:inputs}.

\software{Astra} reads the integral files directly. For conversion to
other formats, the supplied Python script \code{scripts/read_prism_store.py}
reports the integrals with their final orbital indices as text or exports
them as NumPy arrays~\cite{Harris2020NumPy}. For example, to read the overlap
matrix from the output directory \code{results}, run
\begin{lstlisting}[style=prismcode]
python scripts/read_prism_store.py results \
    --file Overlap
\end{lstlisting}
The file \code{docs/OUTPUT_FORMAT.md} specifies the binary records,
orbital ordering, symmetry conventions, and units needed to write a converter.

\bibliography{references,references_LA,references_H2plus}

\end{document}